\documentclass[trackchanges,twocolumn,twocolappendix]{aastex701}
\usepackage{amsmath}
\usepackage{float}
\usepackage{xcolor,soul}

\usepackage{comment}

\graphicspath{{./}{figures/}}

\newcommand{\ha}{\texorpdfstring{\ensuremath{\mathrm{H}\alpha}}{Halpha}}
\newcommand{\Einj}{\ensuremath{\dot{E}_{\rm inj}}}
\newcommand{\Qeta}{\ensuremath{Q_{\eta}}}
\newcommand{\Qnu}{\ensuremath{Q_{\nu}}}
\newcommand{\Qtot}{\ensuremath{Q_{\rm tot}}}
\newcommand{\qeta}{\ensuremath{q_{\eta}}}
\newcommand{\qnu}{\ensuremath{q_{\nu}}}
\newcommand{\Gunif}{\ensuremath{\Gamma_{\rm unif}}}
\newcommand{\nenH}{\ensuremath{n_{e} n_{\rm H}}}
\newcommand{\teddy}{\ensuremath{t_{\rm eddy}}}
\newcommand{\Prm}{\ensuremath{\mathrm{Pr}_{\rm m}}}
\newcommand{\Ms}{\ensuremath{\mathcal{M}_{s}}}
\newcommand{\Tcut}{\ensuremath{T_{\rm cut}}}

\shorttitle{Preferential Dissipative Heating of Cold Gas}
\shortauthors{Liu et al.}

\begin{document}

\title{Preferential Dissipative Heating of Cold Gas in Magnetized Multiphase Turbulence}

\author[0009-0009-1522-9581,gname=Mingxuan,sname=Liu]{Mingxuan Liu}
\affiliation{Department of Astronomy, University of Michigan, Ann Arbor, MI 48109, USA}
\email[show]{mgxnliu@umich.edu}

\author[0009-0002-2669-9908,gname=Mateusz,sname=Ruszkowski]{Mateusz Ruszkowski}
\affiliation{Department of Astronomy, University of Michigan, Ann Arbor, MI 48109, USA}
\email{mateuszr@umich.edu}

\author[0000-0003-3806-8548,gname='Drummond B.',sname=Fielding]{Drummond B. Fielding}
\affiliation{Department of Physics, New York University, New York, NY, 10003, USA}
\email{drummondfielding@gmail.com}

\author[0009-0009-2144-3912,gname=Philipp,sname=Kempski]{Philipp Kempski}
\affiliation{Instituto Superior T\'ecnico, Universidade de Lisboa, 1049-001 Lisboa, Portugal}
\email{philipp.kempski@tecnico.ulisboa.pt}

\author[0000-0001-8822-8031,gname=Luca,sname=Comisso]{Luca Comisso}
\affiliation{Department of Astronomy and Columbia Astrophysics Laboratory, Columbia University, New York, NY 10027, USA}
\email{luca.comisso@columbia.edu}

\begin{abstract}
Cold filaments and clouds are widespread in the multiphase interstellar, circumgalactic, and intracluster media, but the mechanisms responsible for offsetting the fast cooling of this gas remain uncertain. We investigate dissipative heating using three-dimensional simulations of driven magnetohydrodynamic turbulence in radiatively cooling, thermally unstable gas, with explicit resistivity and viscosity. We quantify the conversion of magnetic and kinetic energy into heat and its distribution among the thermal phases. In the numerically converged regime, the volume-integrated dissipative heating rates are insensitive to resistivity and viscosity. The fraction of dissipative heating deposited in cold gas remains essentially unchanged as numerical resolution increases and the transport coefficients decrease. Approximately two thirds of the total dissipative heating occurs in gas at temperatures characteristic of \ha-emitting filaments, even though this gas occupies less than one tenth of the computational volume. Near \(10^4\) K, dissipative heating becomes comparable to radiative cooling, despite the total injected turbulent power amounting to less than 3\% of the radiative cooling rate integrated over the computational domain, highlighting the preferential deposition of turbulent energy in cold gas. These results demonstrate that turbulent dissipation can provide the energy needed to offset radiative cooling in cold filaments, establishing its importance across multiphase astrophysical environments. The amplified magnetic fields and concentrated dissipation in cold filaments warrant further investigation into whether nonthermal particles can be accelerated in situ and, if so, whether they can modify the observed optical emission-line spectra of the filaments.
\end{abstract}

\keywords{
\uat{Interstellar medium}{847} ---
\uat{Circumgalactic medium}{1879} ---
\uat{Intracluster medium}{858} ---
\uat{Magnetic fields}{994} ---
\uat{Magnetohydrodynamical simulations}{1966}
}

\section{Introduction}\label{sec:intro}

Magnetized, multiphase gas is widespread in the interstellar, circumgalactic, and intracluster media. Using magnetohydrodynamic (MHD) simulations of active galactic nucleus (AGN) feedback in giant elliptical galaxies, \citet{Wang2020} demonstrated that cold gas can become magnetically dominated, with magnetic fields transforming cold clouds into narrow filaments and strongly influencing their dynamics. Subsequent cosmological MHD simulations also identified small-scale cold gas structures in the circumgalactic medium and demonstrated the importance of magnetic support in these structures \citep{Nelson2020}. Cold clouds and filaments in these environments often exhibit strong atomic and molecular line emission. A particularly striking example is provided by the extended \ha\ filaments in cool-core galaxy clusters, whose luminosities and unusual emission-line spectra point to the need for a continuing energy supply \citep{Ferland2009}. High-spectral-resolution observations of the filamentary nebula in NGC~1275 have revealed substantial differences in the kinematics of its inner and outer regions, with the extended outer filaments exhibiting remarkably small velocity dispersions \citep{Vigneron2024}. These observations constrain the structure and dynamics of cold filaments but leave open the question of how the energy required to sustain their line emission is supplied and dissipated. Photoionization by young stars or the central active galactic nucleus may contribute to filament emission \citep{McDonald2010}. Thermal conduction and turbulent mixing can also transfer energy from the surrounding intracluster medium (ICM) to the filaments \citep{Fabian2011,Sparks2012}. The resulting heating depends on transport across magnetized interfaces and the area of contact between hot and cold gas \citep{Fabian2011}. Cosmic-ray streaming offers another possible heating mechanism through Alfv\'en waves, with its effectiveness depending on cosmic-ray pressure gradients, wave coupling, and the replenishment of cosmic-ray energy \citep{Ruszkowski2018}. Magnetic reconnection has also been proposed as a source of heating and excitation for optical filaments in cooling flows \citep{SokerSarazin1990,JafeliceFriaca1996}. In the analytic model of \citet{Churazov2013}, buoyant AGN bubbles stretch magnetic fields and bring oppositely directed field components into contact, with the resulting heating power depending on the field geometry and reconnection rate.

In cool-core galaxy clusters, the short radiative cooling time of the central intracluster medium allows thermal instability to amplify density perturbations and produce cold condensations \citep{Sharma2012}. Recent MHD simulations further demonstrate that turbulent mixing can promote cold-gas condensation in cluster atmospheres, with magnetic fields influencing the evolution of the resulting structures \citep{Fournier2026}. These condensations form in a dynamic environment, where AGN feedback and cluster mergers drive bulk and turbulent motions \citep{Lau2017}. Simulations of cool-core clusters have also demonstrated that gravitational motions of precipitating cold gas, together with AGN jets, can contribute to driving turbulence in the multiphase ICM \citep{Wang2021}. Subsequent simulations of self-regulated AGN feedback in cool-core galaxy clusters have confirmed the important role of magnetic fields in shaping and preserving cold filamentary structures \citep{Ehlert2023}. As gas cools and contracts, compression perpendicular to the local magnetic field can amplify its strength through flux freezing. Turbulent motions can further amplify the magnetic field through stretching, while also generating sharp magnetic gradients and current sheets where reconnection and Ohmic dissipation can release magnetic energy \citep{Fielding2023}. Shearing and deformation of the gas also generate velocity gradients that dissipate kinetic energy through viscosity. Together, these processes can provide localized heating within cold, dense structures. Similar conditions arise in the circumgalactic and interstellar media, suggesting that these dissipative heating mechanisms may operate across a broad range of multiphase astrophysical environments.

\citet{Fielding2023} demonstrated the formation of reconnecting cold structures in three-dimensional ideal magnetohydrodynamic simulations of thermally unstable turbulence in the multiphase interstellar medium. Reconnection occurred within cold gas and at interfaces with warmer gas, while energy released in cold current sheets was rapidly radiated. These results establish a physical setting in which reconnection and radiative cooling coexist in cold structures. Assessing dissipation as a filament heat source then requires measuring how magnetic and kinetic energy are converted into heat, how that heating is distributed among thermal phases, and how its magnitude compares with radiative losses.

We study these energetics using three-dimensional MHD simulations of driven, radiatively cooling gas with explicit resistivity and viscosity. A prescribed heating term maintains global thermal balance and is smoothly suppressed below a cutoff temperature well above filament temperatures. By varying the transport coefficients and numerical resolution, we assess the contribution of explicit dissipation and measure its partition between heating channels and gas phases. We find that dissipative heating is concentrated per unit volume in gas with temperatures from $8000$ to $30000$~K, where viscosity supplies most of the explicit heating. The combined Ohmic and viscous input becomes comparable to radiative cooling near the cold temperature peak, supporting dissipative heating as a mechanism for sustaining gas at filament temperatures and powering the cold filaments.

The paper is organized as follows. Section~\ref{sec:methods} describes the numerical model and simulation suite. Section~\ref{sec:results} presents the multiphase structure, assesses the dissipation budget, and compares dissipative heating with radiative cooling. Section~\ref{sec:discussion} discusses the implications for filament heating and the model limitations, and Section~\ref{sec:conclusions} summarizes our conclusions. The appendices present magnetic energy spectra (Appendix~\ref{app:spectra}), the time evolution of the simulations and the global energy budget (Appendix~\ref{app:budget}), mass-weighted statistics (Appendix~\ref{app:mass}), and the spatial distribution of \ha\ and X-ray emissivities (Appendix~\ref{app:emissivity}).

\section{Numerical Methods}\label{sec:methods}

We simulate driven turbulence in a radiatively cooling, thermally unstable plasma with explicit resistivity and viscosity, allowing us to directly calculate the local Ohmic and viscous heating rates. This section describes the governing equations and numerical methods (Section~\ref{sec:equations}); the cooling and heating prescriptions used to sustain a two-phase medium in approximate global thermal balance (Section~\ref{sec:cooling}); the turbulent driving (Section~\ref{sec:driving}); and the initial conditions, simulation suite, and diagnostics used to quantify dissipative heating (Section~\ref{sec:suite}).

\subsection{Governing Equations and Numerical Scheme}\label{sec:equations}

We use Athena++ \citep{Stone2020} to solve the equations of visco-resistive MHD with radiative cooling, heating, and a stochastic acceleration field $\mathbf{a}$ that drives turbulence,
\begin{align}
&\partial_t \rho + \nabla\cdot(\rho\mathbf{v}) = 0, \label{eq:continuity}\\
&\partial_t(\rho\mathbf{v}) + \nabla\cdot\left(\rho\mathbf{v}\mathbf{v} - \mathbf{B}\mathbf{B} + P^{*}\mathsf{I} - \boldsymbol{\Pi}\right) = \rho\mathbf{a}, \label{eq:momentum}\\
&\partial_t\mathbf{B} - \nabla\times\left(\mathbf{v}\times\mathbf{B} - \eta\mathbf{J}\right) = 0, \label{eq:induction}\\
&\partial_t E + \nabla\cdot\big[(E+P^{*})\mathbf{v} - \mathbf{B}(\mathbf{B}\cdot\mathbf{v}) - \boldsymbol{\Pi}\cdot\mathbf{v} + \eta\mathbf{J}\times\mathbf{B}\big] \nonumber\\
&\qquad = \rho\mathbf{v}\cdot\mathbf{a} - \nenH\Lambda(T) + \Gamma(T), \label{eq:energy}
\end{align}
on a uniform Cartesian mesh of $N^{3}$ cells in a triply periodic cube of side $L = 8$~kpc. We adopt an ideal-gas equation of state with adiabatic index $\gamma=5/3$. Here $P^{*} = P + B^{2}/2$, $E = P/(\gamma-1) + \rho v^{2}/2 + B^{2}/2$, $\mathbf{J} = \nabla\times\mathbf{B}$, and the magnetic field is measured in units in which the magnetic pressure is $B^{2}/2$. The viscous stress is $\Pi_{ij} = 2\rho\nu\,\sigma_{ij}$, where $\sigma_{ij} = \tfrac{1}{2}(\partial_i v_j + \partial_j v_i) - \tfrac{1}{3}\delta_{ij}\nabla\cdot\mathbf{v}$ is the traceless rate-of-strain tensor, so the viscosity has no bulk component. The gas is a fully ionized plasma of solar composition with hydrogen mass fraction $X = 0.7$. The temperature is $T = \mu m_{\rm u}P/(k_{\rm B}\rho)$, where $\mu = 0.617$ and $m_{\rm u}$ is the atomic mass unit. The electron and hydrogen densities that enter the cooling rate obey $\nenH = \frac{\mu^{2}}{\mu_{e}\mu_{\rm H}}\,n^{2} \simeq 0.227\,n^{2}$, with $n = \rho/(\mu m_{\rm u})$, $\mu_{e} = 2/(1+X)$, and $\mu_{\rm H} = 1/X$. The rates at which the explicit transport coefficients convert magnetic and kinetic energy into heat,
\begin{equation}
\qeta \equiv \eta J^{2}, \qquad \qnu \equiv 2\rho\nu\,\sigma_{ij}\sigma_{ij},
\label{eq:dissipation}
\end{equation}
are the central quantities of this paper. We set $\eta = \nu$ in every run, i.e., a magnetic Prandtl number $\Prm = 1$, and neglect thermal conduction.

The MHD fluxes are computed with the HLLD Riemann solver \citep{MiyoshiKusano2005} from piecewise-linear reconstructed states \citep{vanLeer1974}, the induction equation is integrated with constrained transport, which keeps $\nabla\cdot\mathbf{B} = 0$ to round-off \citep{EvansHawley1988,GardinerStone2008}, and the solution is advanced with the third-order strong-stability-preserving Runge--Kutta method \citep{ShuOsher1988} at a Courant number of 0.3. The resistive and viscous terms are integrated with first-order Runge--Kutta--Legendre super-time-stepping \citep{Meyer2014} in an operator-split step before each Runge--Kutta update, and the cooling and heating source terms are added at every Runge--Kutta stage as described in Section~\ref{sec:cooling}.

We adopt the unperturbed initial number density \(n_0=1\,{\rm cm^{-3}}\) and temperature \(T_0=10^6\,{\rm K}\), corresponding to a thermal pressure \(P_0=n_0k_{\rm B}T_0\) with \(P_0/k_{\rm B}=10^6\,{\rm K\,cm^{-3}}\). These values specify the initially thermally unstable gas from which the multiphase medium develops (Section \ref{sec:suite}). The length unit is \(L_0=1\,{\rm kpc}\), so the domain spans \(L=8L_0=8\,{\rm kpc}\). With \(\rho_0=\mu m_{\rm u}n_0\), the velocity unit is \(v_0=(P_0/\rho_0)^{1/2}\), and the time unit is \(t_0=L_0/v_0=8.4\,{\rm Myr}\). The code units \(L_0\), \(v_0\), and \(t_0\) remain fixed throughout the simulation suite, independent of numerical resolution and the adopted transport coefficients. Alfvén speeds are reported relative to the adiabatic sound speed of the unperturbed initial state, \(c_{s,0}=\sqrt{\gamma}\,v_0=150\,{\rm km\,s^{-1}}\).

\subsection{Radiative Cooling and Uniform Heating}\label{sec:cooling}

\begin{figure}
\centering
\includegraphics[width=\columnwidth]{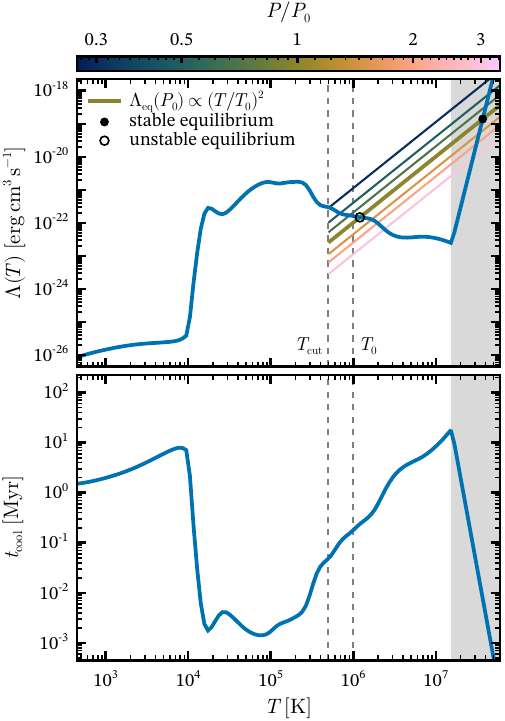}
\caption{Top: adopted cooling function $\Lambda(T)$ (blue), with the imposed $T^{10}$ branch above $T_{\rm hi}$ shaded gray. Straight lines show $\Lambda_{\rm eq}(T;P)$ for $P/P_0=0.3$--3 (color bar; thick line, $P=P_0$), before applying the heating taper. Dashed vertical lines mark \Tcut\ and $T_0$; open and filled circles mark the unstable and stable equilibria at $P_0$. Bottom: radiative cooling time $t_{\rm cool}=\tfrac{3}{2}nk_{\rm B}T/(\nenH\Lambda)$ evaluated at $n=n_0$.}
\label{fig:cooling}
\end{figure}

We adopt the solar-abundance cooling rates of \citet{Schure2009}, using their collisional-ionization-equilibrium (CIE) cooling function between $10^{4}$~K and the transition temperature to our modified high-temperature cooling law, $T_{\rm hi}=1.56\times10^{7}$~K. Below $10^{4}$~K, we use their low-temperature extension based on \citet{DalgarnoMcCray1972}, with a fixed electron fraction $f_i=n_e/n_{\rm H}=1.7\times10^{-3}$ chosen to join the two cooling functions continuously. Because the simulations do not evolve the ionization state, we account for the reduced cooling efficiency of partially ionized gas through the temperature-dependent cooling function $\Lambda(T)$, while retaining the fixed relations between mass density and the electron and hydrogen number densities.\footnote{Specifically, $\Lambda=[2X/(1+X)]\Lambda_{\rm hd}$, where $\Lambda_{\rm hd}$ is the cooling coefficient normalized to $n_{\rm H}^{2}$ in \citet{Schure2009}.} The resulting cooling function is shown in Figure~\ref{fig:cooling}.

We include uniform heating to sustain the hot phase while allowing the cold-gas heating budget to be measured separately. Initially, $t_{\rm cool}(n_0,T_0)=0.18$~Myr, approximately $0.01\,\teddy$, and the radiative losses exceed the injected turbulent power per unit volume by a factor of about 70. Maintaining the hot phase also requires replacing energy lost through pressure work. As cooling gas contracts, the surrounding hot gas expands and does work compressing the cooler material. The associated expansion loss, $-P\nabla\cdot\mathbf{v}<0$, can exceed the local Ohmic and viscous heating by approximately an order of magnitude in the hot gas below its temperature peak. Thus, dissipative heating exceeding radiative cooling alone does not imply that turbulence can sustain the hot reservoir. The uniform heating supplies the additional energy, representing processes such as AGN and stellar feedback that help maintain the hot phase in multiphase astrophysical environments but are not explicitly modeled here.

We prescribe a temperature-dependent volumetric heating rate,
\begin{equation}
\Gamma(T)=\Gunif\,f(T), \qquad
f(T)=\frac{1}{2}\left[1+\tanh\!\left(\frac{T-\Tcut}{\Delta T}\right)\right],
\label{eq:heating}
\end{equation}
where $\Gunif$ is the heating normalization, $\Tcut=0.5\,T_0$ sets the midpoint of the transition between suppressed and full heating, and $\Delta T=0.01\,T_0$ controls the width of this transition. To study filament energetics in a statistically steady multiphase medium, we adopt $\Gunif=2.31\times10^{-23}~{\rm erg\,cm^{-3}\,s^{-1}}$, or 63\% of the volumetric radiative cooling rate at the unperturbed initial density $n_0$ and temperature $T_0$. This rate is low enough for overdense gas to cool and condense into filaments but high enough to sustain a volume-filling hot phase. The heating normalization remains fixed throughout the simulation rather than being adjusted to compensate for radiative losses, allowing global thermal balance to emerge self-consistently (Appendix~\ref{app:budget}). The prescribed heating is effectively zero at \ha-emitting temperatures, where Ohmic dissipation, viscous dissipation, and compressive work can instead offset radiative losses.

Above the heating cutoff, the density-independent heating defines an equivalent cooling function at pressure $P$,
\begin{equation}
\Lambda_{\rm eq}(T;P)
=\frac{\Gunif}{\nenH}
=0.63\,\Lambda(T_0)
\left(\frac{T}{T_0}\right)^2
\left(\frac{P_0}{P}\right)^2.
\label{eq:lambda_eq}
\end{equation}
At fixed pressure, thermal equilibria occur where the radiative cooling function $\Lambda(T)$ intersects the equivalent cooling function $\Lambda_{\rm eq}(T;P)$ defined above. These equilibria are isobarically stable when $d\ln\Lambda/d\ln T>2$ \citep{Field1965}. The physical bremsstrahlung tail, $\Lambda\propto T^{1/2}$, therefore cannot provide a stable isobaric hot equilibrium. At fixed pressure, its volumetric cooling rate decreases as the temperature rises. We modify the radiative cooling function above $T_{\rm hi}$ by adopting a continuous $\Lambda\propto T^{10}$ extension, following the use of steep cooling branches to establish stable phase temperatures in \citet{Fielding2023}. This branch acts as a thermal ceiling, with increased cooling preventing further heating. At $P_0$, the adopted prescription gives an unstable equilibrium at $1.2\,T_0$ and a stable hot equilibrium at $T_{\rm hot}\simeq3.7\times10^{7}$~K. Below $\Tcut$, uniform heating is negligible; the sharp decline in cooling efficiency near $10^{4}$~K instead lengthens the cooling time of the cold gas.

Cooling and heating are integrated at each Runge--Kutta stage using the exact-integration method of \citet{Townsend2009}, with density and the local heating rate held fixed during each source update. Analytically integrating the tabulated net cooling law avoids the energy-loss overshoot of an explicit update when $t_{\rm cool}\ll\Delta t$, so cooling imposes no additional time-step restriction. When the cooling time is much shorter than the sound-crossing time, gas initially cools approximately isochorically before pressure gradients can drive significant compression. This behavior is physically expected, but resolving the subsequent hydrodynamic response requires sufficient spatial and temporal resolution. In particular, the acoustic cooling length, $\ell_{\rm cool}\sim c_s t_{\rm cool}$, can fall below the grid scale. Although the detailed transient evolution and internal structure of individual condensations may not be fully resolved, our resolution study demonstrates that the statistically steady dissipative heating rates are robust over the range of parameters investigated.

\subsection{Turbulence Driving}\label{sec:driving}

We sustain large-scale turbulence with a few-mode Ornstein--Uhlenbeck (OU) forcing \citep{EswaranPope1988,Schmidt2009,Federrath2010}. The imposed acceleration is solenoidal, $\nabla\cdot\mathbf{a}=0$, so that the driving stirs the gas without directly imposing converging flows. This choice allows us to study condensation in a turbulent medium while leaving the locations and morphology of the cold structures to the coupled thermal and dynamical evolution. Cooling-induced contraction can amplify the magnetic field, while turbulent shear and stretching can generate field reversals and current sheets \citep{Fielding2023}, providing sites for the magnetic dissipation measured in this work.

The forcing contains Fourier modes with $k_iL/(2\pi)\in\{\pm1,\pm2\}$ for $i=x,y,z$, restricting direct stirring to large scales. The random mode amplitudes carry a common weighting $\propto|\mathbf{k}|^{-1}$, and the $z$-component is determined from the independently drawn $x$- and $y$-components by $\mathbf{k}\cdot\mathbf{a}_{\mathbf{k}}=0$. The OU process has a prescribed correlation time $t_{\rm corr}=2.1\,t_0$ and a nominal update interval $\Delta t_{\rm drive}=0.01\,t_0$, maintaining a forcing pattern that changes coherently over approximately one eddy turnover time.

Driving is applied through velocity kicks. Because the imposed acceleration $\mathbf{a}$ is independent of gas density, the resulting body force per unit volume, $\rho\mathbf{a}$, and volumetric mechanical power input, $\rho\mathbf{v}\cdot\mathbf{a}$, are larger in denser, colder gas for comparable velocities. This density-independent, large-scale acceleration is physically motivated by processes such as minor mergers, gas sloshing, gravitational forcing, and large-scale AGN-driven flows, in which both thermal phases experience similar large-scale accelerations and move with comparable bulk velocities. At each update, the density-weighted mean perturbation is removed to avoid injecting net momentum, and the amplitude is rescaled so that the increase in total kinetic energy is $\Einj\,\Delta t_{\rm drive}$, with
\[
\Einj=500\,\frac{P_0L_0^3}{t_0}
     =7.6\times10^{42}~{\rm erg\,s^{-1}}.
\]
This corresponds to a box-averaged input of $5.1\times10^{-25}~{\rm erg\,cm^{-3}\,s^{-1}}$. We hold this power fixed across the simulation suite and use it to normalize the Ohmic and viscous heating rates. 
The resulting ratios allow us to compare explicit dissipative heating and the fraction deposited in \ha-emitting gas across different resistivities and numerical resolutions.

The saturated hot gas has a representative three-dimensional rms speed of approximately $220~{\rm km\,s^{-1}}$, with the sonic Mach number $\Ms\simeq0.2$ near the hot-phase temperature peak (Section \ref{sec:multiphase}). The driving therefore maintains subsonic motions in the volume-filling phase, as motivated by the weak turbulence inferred from Perseus X-ray spectroscopy \citep{Hitomi2016}. We define a reference eddy turnover time using the characteristic driving scale $\ell_{\rm inj}=L/2=4~{\rm kpc}$ and a representative turbulent velocity $v_{\rm ref}=220~{\rm km\,s^{-1}}$:
\[
\teddy\equiv\frac{\ell_{\rm inj}}{v_{\rm ref}}
       =2.11\,t_0=17.8~{\rm Myr}.
\]
We use this fixed reference time to normalize simulation times and averaging intervals across the entire simulation suite, independent of the instantaneous rms velocities.

\subsection{Initial Conditions, Simulation Suite, and Diagnostics}\label{sec:suite}

\begin{table*}
\centering
\caption{Simulation suite and time-averaging intervals}
\label{tab:suite}
\small
\setlength{\tabcolsep}{4pt}
\begin{tabular*}{\textwidth}{@{\extracolsep{\fill}}lcrllcl@{}}
\hline\hline
Run family &
$N_{\rm eff}^{3}$ &
$\Delta x$ (pc) &
$\eta=\nu$ ($10^{-4}L_0v_0$) &
Initialization &
$t_{\rm end}/\teddy$ &
Averaging interval ($t/\teddy$) \\
\hline
Survey & $128^3$ & $62.50$ &
$1,3,6,10,15,25,50,80,100,130$ &
Fresh & $\simeq4.74$ & $[2,4.74]$ \\
Survey & $256^3$ & $31.25$ &
$1,3,6,10,15,20,30,50$ &
Fresh & $\simeq4.74$ & $[2,4.74]$ \\
Survey & $512^3$ & $15.63$ &
$1,3,4,6,10,15,20,30$ &
Fresh & $\simeq4.74$ & $[2,4.74]$ \\
Fiducial (F) & $1024^3$ & $7.81$ & $8$ &
Fresh & $\simeq2.37$ & $[2,2.37]$ \\
B16 & $1024^3$ & $7.81$ & $1.6$ &
Restart from F & $\simeq2.87$ & $[2.54,2.87]$ \\
B30 & $1024^3$ & $7.81$ & $3$ &
Restart from F & $\simeq2.87$ & $[2.54,2.87]$ \\
Refined (R) & $2048^3$ & $3.91$ & $3$ &
Refined from F & $\simeq2.50$ & $[2.41,2.50]$ \\
\hline
\end{tabular*}
\par
\begin{minipage}{\textwidth}
\tablecomments{
$\eta$ and $\nu$ denote resistivity (magnetic diffusivity)
and kinematic viscosity, respectively, and are varied
together with $\eta=\nu$.
Ideal-MHD controls with $\eta=\nu=0$ are also included
at resolutions of $128^3$, $256^3$, and $512^3$.
Simulations B16, B30, and R are all initialized from the fiducial simulation F at $t\simeq2.37\,\teddy$.
The averaging intervals specify the time ranges over
which the volume-integrated explicit heating rates are
averaged. For the restart simulations, only the final
two thirds of each post-restart evolution are included.
}
\end{minipage}
\end{table*}

The parameter-survey and fiducial simulations are initialized with gas at rest, uniform pressure $P_0$, and a uniform magnetic field $B_0\hat{z}$ with $\beta_0=50$ ($B_0=8.3~\mu{\rm G}$). We impose an isobaric density perturbation $\rho=\rho_0[1+\delta(\mathbf{x})]$, with $T=T_0/[1+\delta(\mathbf{x})]$, where
\[
\delta(\mathbf{x})=\frac{0.3}{8}\sum_{m=1}^{8}
\sin(\mathbf{k}_m\cdot\mathbf{x}+\phi_m).
\]
We prescribe $\mathbf{k}_m=(2\pi/L)\mathbf{n}_m$, with the ordered mode vectors $\mathbf{n}_m$ given by $(1,0,0)$, $(0,1,0)$, $(0,0,1)$, $(1,1,0)$, $(1,0,1)$, $(0,1,1)$, $(2,0,0)$, and $(0,0,2)$, and corresponding phases $\phi_m=(m-1)\pi/4$. All eight modes satisfy $|\mathbf{k}_m|L/(2\pi)\leq2$, and their equal amplitudes yield an rms density contrast of $0.075$. Their wavelengths range from $L/2$ to $L$. These wavevectors and phases are specified directly, without random sampling. Each grid evaluates the same analytic perturbation at its physical cell centers, so changing the resolution changes only the spatial sampling of the prescribed initial field. Thermal instability therefore develops from a common spatial seed throughout the simulation suite. The subsequent formation of the two-phase medium is described in Section~\ref{sec:multiphase}.

Table~\ref{tab:suite} summarizes the simulation suite and averaging selections. The $128^3$, $256^3$, and $512^3$ surveys and the fiducial $1024^3$ run evolve from the prescribed initial state. The fiducial run uses $\eta=\nu=8\times10^{-4}L_0v_0$ and reaches $t\simeq2.37\,\teddy$.

Three additional simulations, initialized from the final state of the fiducial $1024^3$ simulation at $t\simeq2.37\,\teddy$, extend our investigation to higher resolutions and lower resistivities and viscosities. Two simulations retain the $1024^3$ resolution but reduce both the resistivity and viscosity from $\eta=\nu=8\times10^{-4}L_0v_0$ to $1.6\times10^{-4}L_0v_0$ (B16) and $3\times10^{-4}L_0v_0$ (B30), respectively. Both are evolved for an additional $\simeq0.5\,\teddy$. In the third simulation (R), we double the spatial resolution in each direction to $2048^3$ and reduce the resistivity and viscosity to $\eta=\nu=3\times10^{-4}L_0v_0$, evolving the system for an additional $\simeq\teddy/8$. The choice of transport coefficients and their scaling with resolution are discussed in Section~\ref{sec:numerical}. The purpose of these restarted simulations is to measure the dissipation budget in an already developed multiphase medium, rather than to investigate the initial formation of that medium under different conditions. Over the averaging intervals listed in Table~\ref{tab:suite}, the total explicit heating rate, the fraction deposited in the \ha\ temperature window, and the relative contributions of Ohmic and viscous dissipation within that window exhibit only small temporal fluctuations and no systematic drift. The volume-integrated kinetic and magnetic energies also remain approximately constant. This stability supports the use of restarted simulations to assess the dissipative heating budget following changes in resolution and transport coefficients.

We calculate the local Ohmic and viscous heating rates defined in Equation~(\ref{eq:dissipation}) using the same spatial derivative operators employed in the numerical evolution. We then compute the volume-integrated heating rates,
$\Qeta(t)=\int\qeta\,dV$,
$\Qnu(t)=\int\qnu\,dV$, and
$\Qtot=\Qeta+\Qnu$,
both over the entire computational domain and within the temperature range $8000~{\rm K}\leq T\leq30000~{\rm K}$, which we adopt to represent \ha-emitting gas. This interval includes gas near $10^4$~K, where hydrogen recombination produces \ha\ emission, as well as warmer, partially neutral gas in which collisional excitation of hydrogen can also contribute to \ha\ emission \citep{Raga2015}. A similar temperature selection extending to $30000$~K has been used to identify \ha-emitting gas in simulations of radiatively cooling clouds in galactic winds \citep{Cooper2009}. The time-averaged, volume-integrated heating rates, normalized by \Einj, allow us to compare the dissipated power with the injected turbulent power. These measurements include heating in intermittent current sheets and regions of strong velocity shear. By examining the dependence of the heating rates on numerical resolution and the adopted resistivity and viscosity, we assess their numerical convergence and the sensitivity of the total heating, the relative contributions of Ohmic and viscous dissipation, and the fraction deposited in \ha-emitting gas to the transport coefficients (Section~\ref{sec:numerical}).

To examine how dissipation competes with radiative losses across the gas phases, we construct the local ratios
\begin{equation}
\mathcal{R}_{\eta}=\frac{\qeta}{\nenH\Lambda},
\qquad
\mathcal{R}_{\nu}=\frac{\qnu}{\nenH\Lambda},
\qquad
\mathcal{R}=\mathcal{R}_{\eta}+\mathcal{R}_{\nu}.
\label{eq:ratio}
\end{equation}
These local ratios are formed cell by cell before averaging in 128 logarithmic temperature bins spanning $10^{-3}\leq T/T_0\leq10^2$. We use volume weighting in the main text and mass weighting in Appendix~\ref{app:mass}.

\section{Results}\label{sec:results}

\subsection{Emergence of a Magnetized Two-phase Medium}\label{sec:multiphase}

\begin{figure*}[t!]
\centering
\includegraphics[width=\textwidth]{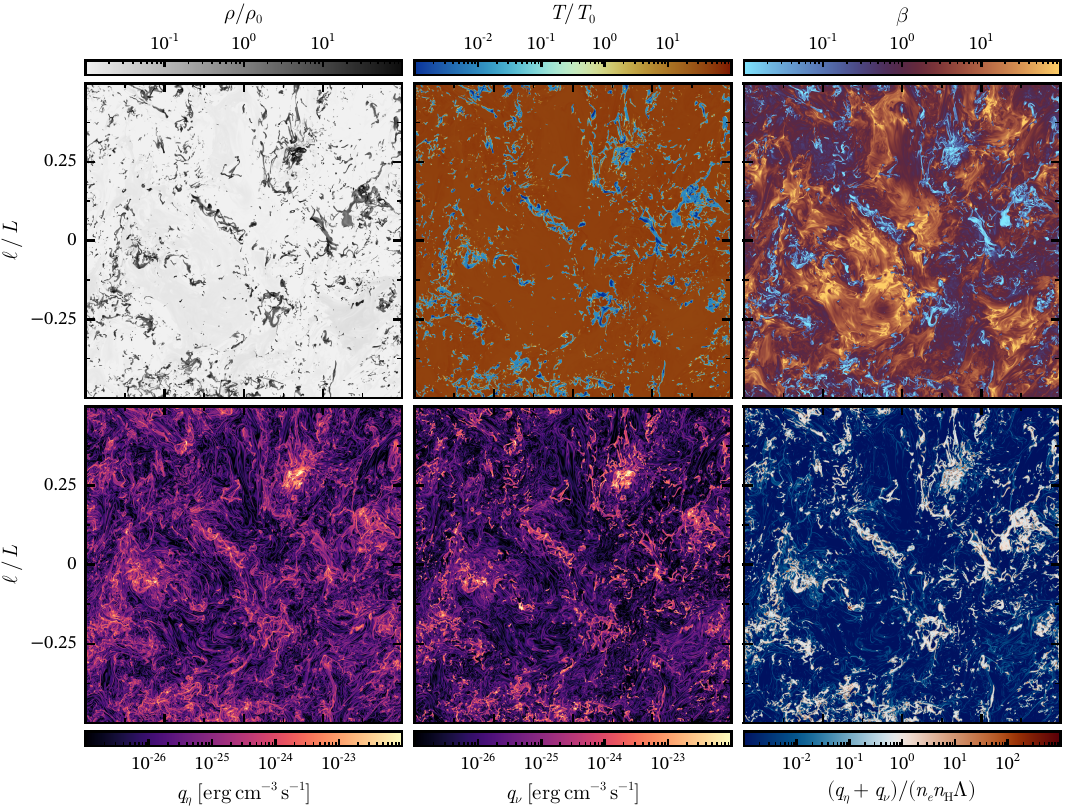}
\caption{Central slices of the effective $2048^3$ simulation at $t=2.5\,\teddy$, following a uniform refinement of the final fiducial $1024^3$ checkpoint. The upper row shows density, temperature, and plasma beta; the lower row shows Ohmic heating, viscous heating, and the local heating-to-cooling ratio $\mathcal R$ defined in Equation~(\ref{eq:ratio}). The two heating maps share the same color scale.}
\label{fig:maps}
\end{figure*}

\begin{figure}
\centering
\includegraphics[width=\columnwidth]{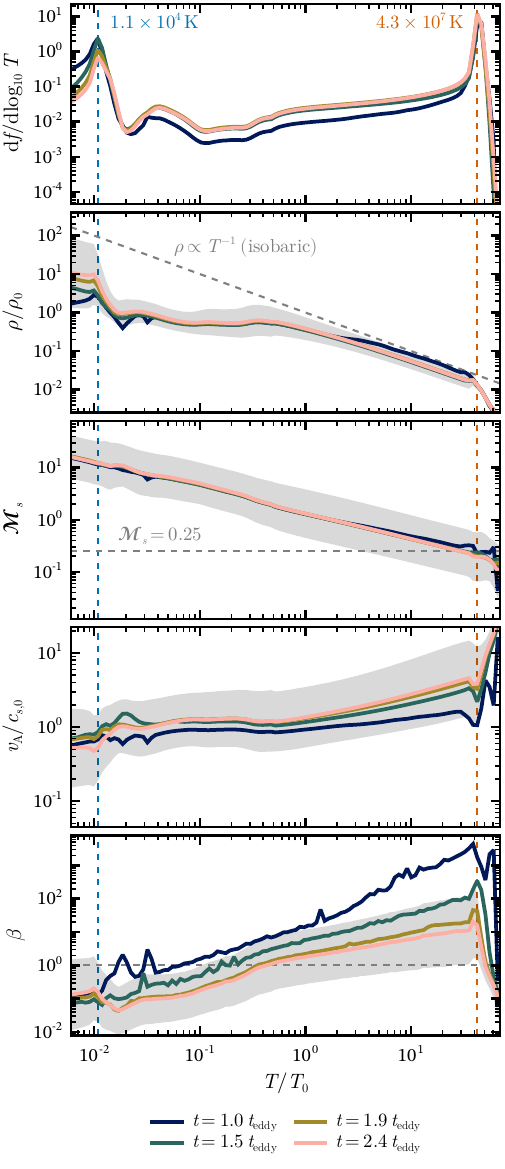}
\caption{Temperature distribution and temperature-dependent gas properties in the fiducial $1024^3$ simulation at the times indicated in the legend. The upper panel shows the volume fraction of gas per logarithmic temperature interval. The four panels below show the volume-weighted mean density, mean sonic Mach number in the lab frame, rms Alfv\'en speed, and mean plasma beta, calculated within temperature bins. Gray bands indicate cell-to-cell scatter in the final snapshot, extending from $q_c10^{-2\sigma}$ to $q_c10^{2\sigma}$, where $q_c$ is the plotted value and $\sigma$ is the standard deviation of $\log_{10}q$ within each temperature bin. Blue and red vertical lines mark the cold and hot temperature peaks in the final snapshot.}
\label{fig:profiles}
\end{figure}

Cold, dense gas forms a fragmented filamentary network embedded in diffuse hot gas (Figure~\ref{fig:maps}). The maps show the $2048^3$ simulation at $t=2.5\,\teddy$, obtained by restarting the fiducial $1024^3$ simulation with a uniformly refined mesh. Figure~\ref{fig:profiles} presents the statistics of the fiducial $1024^3$ simulation. Unless otherwise stated, the measurements reported below are taken from the final snapshot of the fiducial $1024^3$ simulation at $t=2.37\,\teddy$. In the statistically steady state, the temperature distribution is bimodal, with peaks near $1.1\times10^4$ and $4.3\times10^7\,{\rm K}$ (Figure~\ref{fig:profiles}). Gas with $T>10^6\,{\rm K}$ occupies approximately $87\%$ of the box, while gas within the adopted \ha\ temperature interval, $8000\,{\rm K}\leq T\leq30000\,{\rm K}$, occupies $8.7\%$. The volume-weighted mean densities within temperature bins centered on the cold and hot peaks are $\langle\rho\rangle_V/\rho_0\simeq6.7$ and $0.013$, respectively, corresponding to a density contrast of approximately $500$.

The volume-weighted mean density as a function of temperature deviates substantially from the $\rho\propto T^{-1}$ scaling expected for gas at approximately constant pressure. In particular, $\langle\rho\rangle_V/\rho_0$ remains between approximately $0.5$ and $1$ over $2\times10^4\,{\rm K}\lesssim T\lesssim5\times10^5\,{\rm K}$. For gas to cool at approximately constant pressure, sound waves must restore pressure balance on a timescale shorter than the cooling time \citep{Field1965}. Near $10^5\,{\rm K}$, the cooling time is approximately $3\times10^3\,{\rm yr}$, whereas the sound-crossing time across one grid cell is $\Delta x/c_s\simeq1.6\times10^5\,{\rm yr}$. Gas can therefore cool substantially before pressure balance is restored on the grid scale, potentially explaining the weak dependence of mean density on temperature. However, the corresponding cooling length, $c_s t_{\rm cool}\simeq0.02\Delta x$, is unresolved. Consequently, the detailed density--temperature relationship in gas cooling rapidly near the peak of the radiative cooling function at $T\sim10^5\,{\rm K}$ should be interpreted with caution (Section~\ref{sec:cooling}).

The cold and hot phases also differ in their relative contributions of thermal and magnetic pressure. Near the cold temperature peak, $\langle P_{\rm mag}\rangle_V\simeq0.88P_0$ and $\langle P\rangle_V\simeq0.07P_0$, indicating that magnetic pressure dominates over thermal pressure in the cold gas and can resist compression perpendicular to the local magnetic field. At the hot peak, thermal pressure dominates, with $\langle P\rangle_V\simeq0.56P_0$ and $\langle P_{\rm mag}\rangle_V\simeq0.16P_0$. The corresponding volume-weighted mean plasma beta, calculated by averaging $\beta=P/P_{\rm mag}$ over cells within each temperature bin, is $\langle\beta\rangle_V\simeq0.16$ and $16$ in the cold and hot phases, respectively. The rms magnetic field strengths in these temperature bins are approximately $6.6B_0$ and $2.8B_0$, suggesting amplification relative to the initial field in both phases. Despite the large density contrast between the cold and hot gas, the magnetic field is only about $2.4$ times stronger in the cold phase. This relatively modest contrast could reflect preferential accumulation of gas along magnetic field lines, magnetic resistance to perpendicular compression, or redistribution of magnetic flux through nonideal processes and dynamo amplification in the hot phase.

The rms gas speed relative to the fixed simulation grid (i.e., the lab frame), calculated within each temperature bin, remains of order $200\,{\rm km\,s^{-1}}$ in both the cold and hot phases. Because the gas speed depends only weakly on temperature, while the sound speed scales as $c_s\propto T^{1/2}$, gas motions in this frame are supersonic in the cold phase and subsonic in the hot phase. The corresponding volume-weighted mean sonic Mach numbers, calculated from the local ratio $\Ms=|\mathbf{v}|/c_s$, are $\langle\Ms\rangle_V\simeq12$ and $0.19$ at the cold and hot temperature peaks, respectively (Figure~\ref{fig:profiles}). These Mach numbers include bulk motions of the gas and should not be interpreted as measurements of the internal velocity dispersion of individual filaments.

At the final snapshot, the hot temperature peak lies on the adopted steep high-temperature branch of the cooling function. Near this temperature, the volume-averaged radiative cooling rate per unit volume is approximately equal to the prescribed uniform heating rate. In contrast, uniform heating is negligible near the cold temperature peak at $1.1\times10^4\,{\rm K}$ because it is suppressed below $0.5T_0$. At this temperature, the volume-weighted mean of the local heating-to-cooling ratios reaches $\langle\mathcal R\rangle_V\simeq1.5$ (Section~\ref{sec:ratio}), indicating that explicit Ohmic and viscous dissipation can compete with radiative cooling. The volume-averaged net compressive heating rate is approximately an order of magnitude smaller than the explicit dissipative heating rate. Ohmic and viscous dissipation therefore dominate the measured heating of gas near the cold temperature peak. The distinction between averaging local heating-to-cooling ratios and calculating the ratio of total heating to total cooling within a temperature bin is discussed in Section~\ref{sec:ratio}.

Figure~\ref{fig:maps} shows spatially intermittent Ohmic and viscous heating associated with the cold filamentary network. Regions of enhanced Ohmic and viscous dissipation form elongated structures that frequently overlap, and in some parts of the cold gas, the combined dissipative heating rate is comparable to or exceeds the local radiative cooling rate ($\mathcal R\gtrsim1$). Previous multiphase simulations have identified reconnecting current sheets within cold gas, at interfaces between thermal phases, and in the warmer volume-filling gas \citep{Fielding2023}. The following subsections quantify the total Ohmic and viscous heating rates and their distribution among the thermal phases. Appendix~\ref{app:budget} presents the time evolution of the $512^3$ parameter-survey simulations and identifies the interval used to calculate time-averaged heating rates.

\subsection{Explicit versus Numerical Dissipation}\label{sec:numerical}

To interpret the spatial distribution of dissipative heating, we must first establish that the adopted resistivity and viscosity affect the resolved flow and that the associated heating rates are significant. Athena++ evolves total energy conservatively, converting dissipated kinetic and magnetic energy into internal energy \citep{Stone2020}. However, numerical dissipation also occurs when $\eta=\nu=0$, and its magnitude depends on the numerical method, resolution, and flow \citep{Rembiasz2017}. We therefore examine the explicitly calculated Ohmic and viscous heating rates, $\qeta$ and $\qnu$, and their volume integrals, $\Qeta$ and $\Qnu$, defined in Section~\ref{sec:suite}. By examining their dependence on the transport coefficients and numerical resolution, we assess the extent to which explicit dissipation accounts for the conversion of kinetic and magnetic energy into heat.

The $512^3$ parameter survey shows that even the smallest nonzero transport coefficients, $\eta=\nu=10^{-4}L_0v_0$, reduce magnetic power at intermediate and high wavenumbers relative to the ideal-MHD control. Larger coefficients produce stronger suppression. Appendix~\ref{app:spectra} presents the magnetic energy spectra and discusses their dependence on resistivity and viscosity. These spectral differences demonstrate that, for sufficiently large transport coefficients, explicit resistivity and viscosity dominate over numerical diffusion in determining the magnetic energy distribution. We define the ratio of the explicitly dissipated power to the injected turbulent power as
\begin{equation}
f_{\rm exp}\equiv\frac{\langle\Qeta+\Qnu\rangle_t}{\Einj},
\label{eq:fexp}
\end{equation}
where the numerator is the time-averaged, volume-integrated explicit heating rate. Across the $512^3$ parameter survey, $f_{\rm exp}$ increases from $0.16$ at $\eta=\nu=10^{-4}L_0v_0$ to $1.10$ at $\eta=\nu=3\times10^{-3}L_0v_0$. 

Gas pressure can also do work on the flow, converting thermal energy into kinetic energy. This kinetic energy can subsequently be dissipated through viscosity or transferred to magnetic energy through field stretching and eventually dissipated through Ohmic heating. Because gas in the multiphase medium undergoes both heating (from external uniform heating and dissipation) and radiative cooling, regions with net heating reach higher pressures and push on the surrounding flow as they expand, whereas regions with net cooling drop to lower pressures and require less kinetic energy to be compressed. Since total expansion and compression balance across the simulation volume, a positive correlation between gas pressure and velocity divergence implies that
expansion at higher pressure transfers more energy into the flow than compression at lower pressure removes, allowing net positive pressure work, $\int_V P(\nabla\cdot\mathbf{v})\,dV > 0$, even when the total kinetic and magnetic energy is statistically steady. Net positive pressure work on the flow could therefore help explain why $f_{\rm exp}$ exceeds unity, since the denominator includes only the external driving power.

Assessing the resolution dependence of the explicitly dissipated power requires determining how the resistivity and viscosity should scale with grid spacing to keep the characteristic dissipative scales resolved. As a starting point, we estimate the scale at which resistive dissipation becomes comparable to the nonlinear transfer of energy toward smaller scales through turbulence. Assuming velocity fluctuations follow $\delta v_\ell\sim(\varepsilon\ell)^{1/3}$, where $\varepsilon$ is the turbulent energy cascade rate per unit mass \citep{Kolmogorov1991}, we equate the eddy turnover time, $\ell/\delta v_\ell$, to the resistive dissipation timescale, $\ell^2/\eta$. This gives a characteristic resistive scale $\ell_\eta\sim(\eta^3/\varepsilon)^{1/4}$. Requiring this scale to remain resolved by approximately the same number of grid cells yields $\eta\propto(\Delta x)^{4/3}$, provided that $\varepsilon$ remains approximately constant \citep{Shivakumar2025}. A similar scaling, $\eta_{\rm num}\propto(\Delta x)^{1.34}$, was measured for the effective numerical resistivity in simulations of subsonic MHD turbulence using an Athena++-based numerical scheme \citep{Grete2023}. The Kolmogorov estimate and the similar scaling of numerical resistivity reported above motivate testing $\eta=\nu\propto(\Delta x)^{4/3}$ in our radiatively cooling, multiphase flow. We assess its usefulness for choosing transport coefficients by checking whether $f_{\rm exp}$ remains approximately constant across resolutions.

\begin{figure}
\centering
\includegraphics[width=\columnwidth]{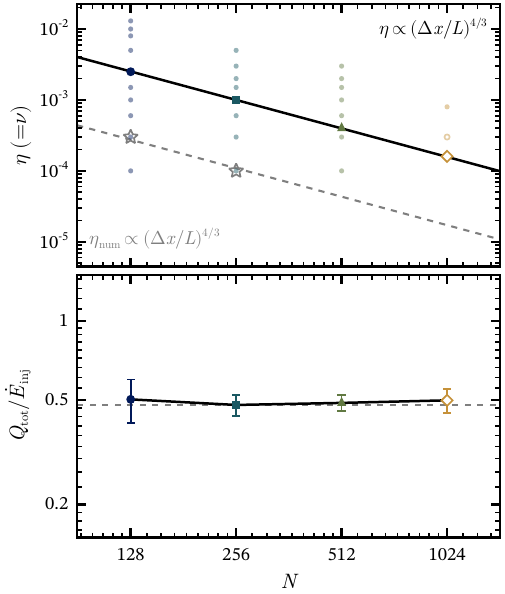}
\caption{Dependence of the adopted resistivity, viscosity, and explicit dissipative heating on numerical resolution. All transport coefficients in the upper panel are given in units of $L_0v_0$. The solid line shows the resolution dependence $\eta_{\rm ref}(N)=\nu_{\rm ref}(N)\propto N^{-4/3}$ defined by Equation~(\ref{eq:eta_resolution}).
Large colored symbols indicate the simulated values of resistivity and viscosity closest to this scaling, while smaller, faint symbols indicate the other values explored at each resolution. Gray stars mark approximate values of resistivity at which the magnetic energy spectra begin to differ noticeably from the corresponding ideal-MHD simulations at resolutions of $128^3$ and $256^3$. These values provide rough estimates of the effective numerical resistivity, $\eta_{\rm num}$. The dashed line follows the same $N^{-4/3}$ scaling, with its normalization determined by these estimates. The lower panel shows the ratio of the time-averaged explicit dissipative heating rate to the injected turbulent power, $f_{\rm exp}$, for the selected simulations. Filled colored symbols represent simulations evolved from the prescribed initial conditions. The open symbol at $1024^3$ represents simulation B16, restarted from the fiducial $1024^3$ simulation with reduced resistivity and viscosity, $\eta=\nu=1.6\times10^{-4}L_0v_0$. Table~\ref{tab:suite} specifies the time intervals used to calculate the average heating rates. Error bars indicate three times the standard deviation of the heating rate measured over these intervals.}
\label{fig:numdiss}
\end{figure}

To test the resolution scaling in the regime where explicit heating remains sensitive to the transport coefficients, we adopt the $256^3$ simulation with $\eta=\nu=10^{-3}L_0v_0$ and $f_{\rm exp}\simeq0.5$ as our reference. Applying the scaling $\eta=\nu\propto(\Delta x)^{4/3}$ derived above gives
\begin{equation}
\eta_{\rm ref}(N)=10^{-3}L_0v_0
\left(\frac{256}{N}\right)^{4/3},
\label{eq:eta_resolution}
\end{equation}
where $N=L/\Delta x$ is the number of grid cells along each side of the computational domain, and $\nu_{\rm ref}=\eta_{\rm ref}$. The exponent $4/3$ is prescribed by the preceding theoretical argument rather than determined by fitting the simulation results. As the resolution increases, this relation specifies how the resistivity and viscosity should decrease to maintain approximately the same number of grid cells across the characteristic dissipative scale. For each resolution, we select the simulation with transport coefficients approximately following Equation~(\ref{eq:eta_resolution}) and calculate $f_{\rm exp}$ from its measured Ohmic and viscous heating rates.
Figure~\ref{fig:numdiss} shows that $f_{\rm exp}$ remains between $0.48$ and $0.50$ as the resolution increases from $128^3$ to $1024^3$. The nearly constant $f_{\rm exp}$ provides an empirical basis for using this scaling to select coefficients over the tested resolution range. Different spectral shapes can yield the same integrated dissipative power, so agreement in this diagnostic does not require the velocity fluctuations to obey the Kolmogorov scaling used in the derivation. This distinction is important because our multiphase simulations do not exhibit Kolmogorov-like velocity spectra, even though the $(\Delta x)^{4/3}$ scaling holds empirically.

For the filament-heating analysis, we use larger transport coefficients approximately equal to $5\eta_{\rm ref}(N)$, where the measured explicit heating is comparable to the injected turbulent power. The fiducial $1024^3$ simulation has $\eta=\nu=8\times10^{-4}L_0v_0\simeq5\eta_{\rm ref}(1024)$ and $f_{\rm exp}\simeq1.1$. The uniformly refined $2048^3$ simulation has $\eta=\nu=3\times10^{-4}L_0v_0\simeq5\eta_{\rm ref}(2048)$ and $f_{\rm exp}\simeq1.00$ over its averaging interval of $0.078\,\teddy$. Including simulations at lower resolutions with similarly scaled resistivity and viscosity, the measured values of $f_{\rm exp}$ range from $1.00$ to $1.1$ across resolutions from $128^3$ to $2048^3$ (Figure~\ref{fig:convergence}). The fact that $f_{\rm exp}$ approaches unity as the transport coefficients increase, and remains close to unity when both the resolution and the coefficients are varied according to the adopted scaling, is consistent with explicit Ohmic and viscous dissipation accounting for most of the injected turbulent power. The suppression of small-scale magnetic power shown in the upper panel of Figure~\ref{fig:spectra} (Appendix~\ref{app:spectra}) provides additional evidence that the explicit resistivity and viscosity affect the resolved magnetic structures.

For a statistically steady mechanical energy budget, provided that net pressure work is small compared with \Einj, $f_{\rm exp}\sim1$ indicates that explicit Ohmic and viscous dissipation account for most of the injected turbulent power. We select the resistivity and viscosity to operate in this regime. We then use the measured local heating rates to determine where the dissipated energy is deposited and the relative contributions of Ohmic and viscous dissipation. Section~\ref{sec:where} quantifies the fraction of dissipative heating deposited in \ha-emitting gas and examines how this fraction and the relative contributions of Ohmic and viscous dissipation depend on numerical resolution, resistivity, and viscosity.

\subsection{Distribution of Dissipative Heating Among Thermal Phases}\label{sec:where}

\begin{figure*}
\centering
\includegraphics[width=\textwidth]{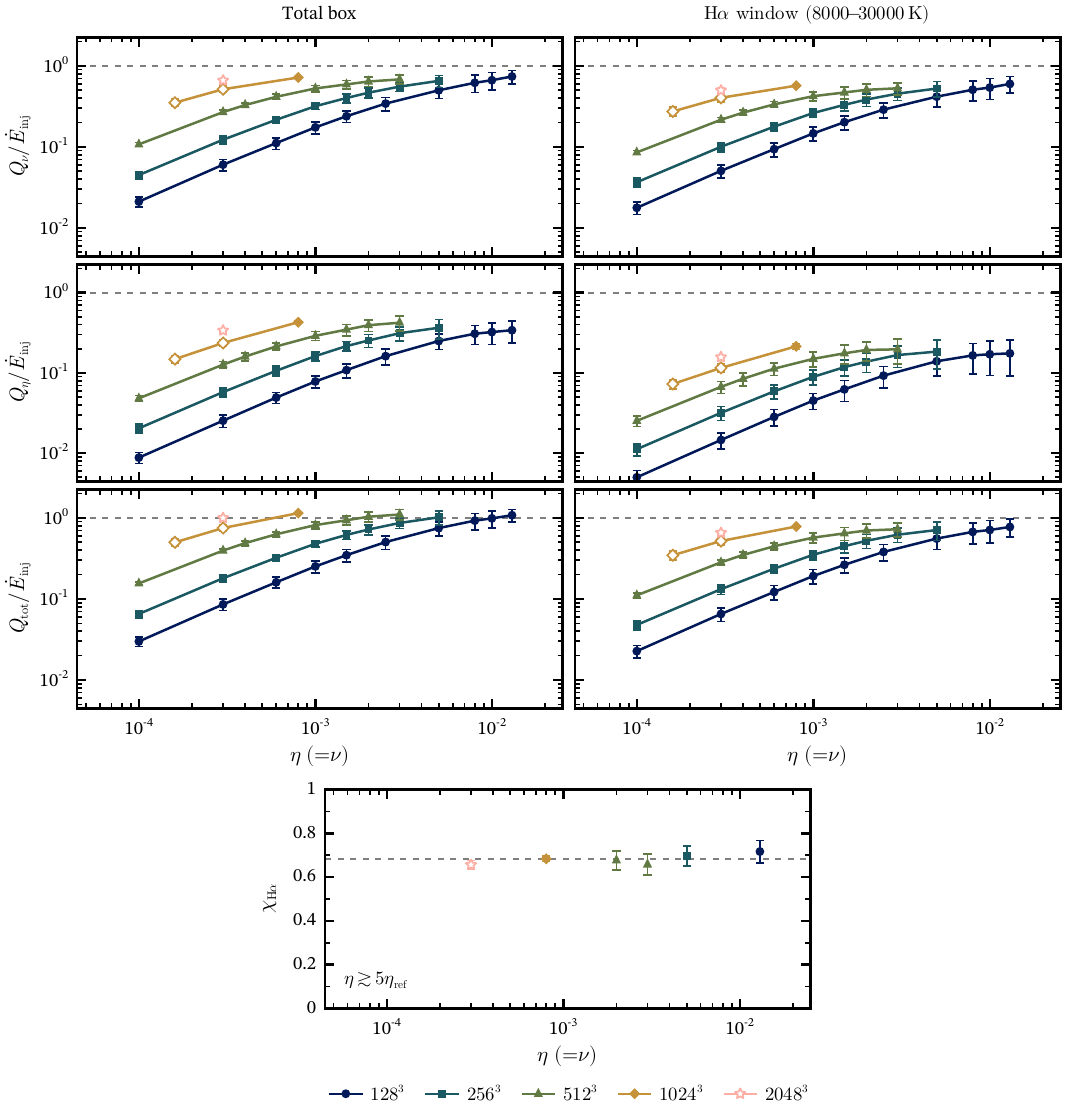}
\caption{
Time-averaged Ohmic and viscous heating rates, integrated over the entire computational domain (left column) and over gas with $8000~{\rm K}\leq T\leq30000~{\rm K}$ (right column), normalized by the injected turbulent power, \Einj.
All horizontal axes show $\eta=\nu$ in units of $L_0v_0$.
In the upper three rows, the panels show, from top to bottom, viscous heating, Ohmic heating, and their sum.
The bottom panel shows the fraction of total Ohmic and viscous heating deposited in gas within the adopted \ha-emitting temperature range, $\chi_{\ha}=\langle Q_{\rm tot,\ha}\rangle_t/\langle Q_{\rm tot}\rangle_t$. At $128^3$, $256^3$, $1024^3$, and $2048^3$, we select the simulations with the largest resistivity and viscosity explored at each resolution, corresponding to $\eta\gtrsim5\eta_{\rm ref}$ (Equation~(\ref{eq:eta_resolution})), for which the total explicit heating rate is comparable to the injected turbulent power. At $512^3$, we include both the simulation with $\eta\simeq5\eta_{\rm ref}$ and the one with $\eta\simeq7.6\eta_{\rm ref}$, the latter corresponding to the largest transport coefficients explored at this resolution.
Including both points allows us to assess the sensitivity of the heating fraction to the transport coefficients at fixed numerical resolution. The dashed line in this panel marks the unweighted mean of the six plotted values of $\chi_{\ha}$. Filled symbols represent simulations evolved from the prescribed initial conditions.
Open symbols represent simulations restarted from the final state of the fiducial $1024^3$ simulation, either at the same resolution with reduced resistivity and viscosity or after uniform refinement to $2048^3$.
The time intervals used for averaging are listed in Table~\ref{tab:suite}.
For restarted simulations, only the evolution following the restart is included in these averages.
Error bars show $\pm3\sigma$ temporal scatter over the corresponding averaging intervals, where $\sigma$ is the sample standard deviation.
}
\label{fig:convergence}
\end{figure*}

The total Ohmic and viscous heating rates integrated over the computational domain indicate how much energy is converted into heat through explicit dissipation, but do not reveal how this heating is distributed among the thermal phases. The left column of Figure~\ref{fig:convergence} shows the volume-integrated Ohmic and viscous heating rates, both separately and combined, normalized by the injected turbulent power, \Einj. At a given numerical resolution, the normalized total heating rate, $\langle\Qeta+\Qnu\rangle_t/\Einj$, generally increases with increasing resistivity and viscosity and begins to level off near unity (Section~\ref{sec:numerical}). In this regime, the injected turbulent power largely determines the total dissipative heating rate, while the resistivity and viscosity influence the magnetic-field and velocity gradients, and consequently the spatial scales and locations where energy is dissipated.

The right column of Figure~\ref{fig:convergence} shows the Ohmic and viscous heating rates integrated over gas in the temperature range $8000~{\rm K}\leq T\leq30000~{\rm K}$, which we use to identify \ha-emitting gas. We quantify the importance of dissipative heating in this temperature range using two ratios: the heating rate in the selected gas relative to the injected turbulent power, and the fraction of the total dissipative heating deposited in this gas. These quantities are defined as
\begin{equation}
f_{\ha}\equiv\frac{\langle Q_{\rm tot,\ha}\rangle_t}{\Einj},
\qquad
\chi_{\ha}\equiv\frac{\langle Q_{\rm tot,\ha}\rangle_t}{\langle\Qtot\rangle_t}
=\frac{f_{\ha}}{f_{\rm exp}},
\label{eq:window_fractions}
\end{equation}
where $Q_{\rm tot,\ha}$ is the sum of the Ohmic and viscous heating rates integrated over gas within the selected temperature range. The time averages in both ratios are calculated over the same intervals specified in Table~\ref{tab:suite}. At sufficiently large transport coefficient values, approximately five times those predicted by Equation~(\ref{eq:eta_resolution}), the total explicit dissipative heating rate is nearly equal to the injected turbulent power at all numerical resolutions considered. Across these simulations, with resolutions ranging from $128^3$ to $2048^3$, $f_{\ha}$ ranges from $0.66$ to $0.78$. Because the total explicit dissipative heating approximately balances the injected turbulent power ($f_{\rm exp}\simeq1$), $f_{\ha}$ and $\chi_{\ha}$ are nearly identical. We focus on $\chi_{\ha}$, which directly measures the fraction of total Ohmic and viscous heating deposited within the adopted \ha\ temperature window.

The bottom panel of Figure~\ref{fig:convergence} shows $\chi_{\ha}$ directly, allowing us to compare the fraction of dissipative heating deposited in \ha-emitting gas across numerical resolutions. At $128^3$, $256^3$, $1024^3$, and $2048^3$, we select the simulations with the largest available resistivity and viscosity, corresponding approximately to $\eta=\nu=5\eta_{\rm ref}$. At $512^3$, we show two simulations: one with $\eta=\nu\simeq5\eta_{\rm ref}$, following the same scaling, and another with $\eta=\nu\simeq7.6\eta_{\rm ref}$, corresponding to the largest transport coefficients explored at this resolution in our parameter survey. Including both allows us to assess the sensitivity of the heating fraction to the transport coefficients at fixed numerical resolution. Across numerical resolutions from $128^3$ to $2048^3$, $\chi_{\ha}$ remains between approximately $0.66$ and $0.72$, despite a factor of more than $40$ decrease in resistivity and viscosity. For better-resolved runs, from $256^3$ to $2048^3$, this range narrows to $0.66$–$0.70$ with small, non-monotonic variations. Increasing $\eta$ in the $512^3$ case changes $\chi_{\ha}$ only from about $0.68$ to $0.66$. These comparisons support the numerical robustness of the preferential deposition of dissipative heating in \ha-emitting gas, even though it occupies only a small fraction of the simulation volume.

The relative insensitivity of the dissipative heating rates to resistivity, viscosity, and numerical resolution can be understood in terms of the turbulent energy supply. Energy injected by large-scale driving is transferred through nonlinear interactions to smaller scales, where it is ultimately converted into heat. Provided that the Ohmic and viscous dissipation scales remain adequately resolved, decreasing the resistivity and viscosity allows stronger magnetic-field and velocity gradients to develop. Because the corresponding heating rates depend on the transport coefficients multiplied by the squares of these gradients, the stronger gradients can compensate for the smaller coefficients, leaving the integrated dissipative heating rates approximately unchanged (analogous to the zeroth law of turbulence) even when dissipation within individual current sheets depends on resistivity. This behavior does not require the high Lundquist numbers associated with resistivity-independent, plasmoid-mediated reconnection. While the approximate balance between injected and dissipated power is expected from the global energy budget, the nearly constant fraction of dissipative heating deposited in \ha-emitting gas is a more informative result. It suggests that the distribution of heating among the thermal phases is primarily determined by the resolved turbulent dynamics and multiphase structure, rather than the detailed properties of individual dissipation regions.

The fiducial $1024^3$ simulation provides a more detailed illustration of how dissipative heating is concentrated in cold gas. In its final snapshot, shown in Figure~\ref{fig:profiles}, gas with $8000~{\rm K}\leq T\leq30000~{\rm K}$ occupies approximately $9\%$ of the computational volume but contains $48\%$ of the total mass and receives $68\%$ of the instantaneous Ohmic and viscous heating, consistent with the time-averaged result that approximately two thirds of the dissipative heating is deposited in this gas. The average dissipative heating rate per unit volume within this gas is therefore approximately eight times the average over the entire computational domain. Similarly, the dissipative heating rate per unit mass is approximately $1.4$ times the domain-wide average. These results demonstrate that cold gas is a major site of dissipative heating despite occupying only a small fraction of the simulation volume.

Both Ohmic and viscous dissipation contribute to the preferential heating of \ha-emitting gas, although a larger fraction of the total viscous heating is deposited in this temperature range. In the fiducial simulation, approximately $50\%$ of the total Ohmic heating and $80\%$ of the total viscous heating occur in gas with $8000~{\rm K}\leq T\leq30000~{\rm K}$. Consequently, viscous dissipation accounts for approximately three quarters of the total explicit heating deposited in this gas, exceeding the Ohmic contribution by a factor of nearly three. Across the simulations shown in Figure~\ref{fig:convergence}, the viscous contribution ranges from approximately $70\%$ to $80\%$. Although the magnetic Prandtl number is fixed at $\Prm=\nu/\eta=1$, the relative amounts of Ohmic and viscous heating also depend on the gas density and the spatial gradients of the magnetic field and velocity. Unequal Ohmic and viscous dissipation rates at equal transport coefficients have also been reported in simulations of isothermal MHD turbulence \citep{Brandenburg2014}.

Although the density-independent acceleration $\mathbf{a}$ injects more mechanical power per unit volume ($\rho\mathbf{v}\cdot\mathbf{a}$) into denser, colder gas---roughly in proportion to mass given the comparable bulk speeds of both phases---this does not by itself dictate where the energy is dissipated. In the fiducial simulation, the \ha-emitting gas receives a larger share of the dissipative heating ($\simeq 68\%$) than its mass fraction ($\simeq 48\%$), and mechanical energy injected on large scales can be transferred between phases before thermalizing. Moreover, because the solenoidal forcing acts exclusively on large scales ($L/2$ to $L$), it drives coherent bulk motions of the cold structures rather than directly creating internal velocity shear or magnetic gradients. Nonlinear interactions then produce magnetic-field and velocity gradients on smaller spatial scales. Even in incompressible MHD turbulence, energy dissipation can be highly intermittent, with Ohmic heating concentrated in thin current sheets \citep{Zhdankin2014}. In our simulations, radiative cooling also produces dense condensations and modifies the magnetic-field and velocity structure, creating conditions in which dissipative heating can become concentrated within and around the cold gas.

As gas cools and contracts, compression perpendicular to the local magnetic field can amplify its strength, while turbulent motions can further amplify the field through stretching. Turbulent deformation can also bring differently oriented magnetic fields into contact, generating current sheets with sharp magnetic gradients and enhanced Ohmic heating, $\qeta$. Previous simulations of thermally unstable magnetized gas have identified reconnecting current sheets within and around cold condensations \citep{Fielding2023}. Turbulent motions also drive velocity shear that dissipates kinetic energy through viscosity. At fixed kinematic viscosity and velocity strain, the local viscous heating rate, $\qnu=2\rho\nu\sigma_{ij}\sigma_{ij}$, increases with gas density. The combination of strong magnetic gradients and viscous dissipation in dense gas can therefore explain the concentration of both Ohmic and viscous heating within and around the filamentary structures. The spatial distributions of these heating processes relative to the cold gas are illustrated in Figure~\ref{fig:maps}, which shows the uniformly refined $2048^3$ simulation at $t\simeq2.5\,\teddy$.

At the final snapshot of the fiducial simulation, the injected turbulent power, \Einj, is less than $3\%$ of the total radiative cooling rate integrated over the computational domain. Turbulent energy injection alone is therefore insufficient to maintain global thermal balance. The prescribed uniform heating supplies most of the energy required to maintain the hot gas but is negligible within the \ha-emitting temperature range. In contrast, Ohmic and viscous dissipation deposit much of the injected turbulent power directly into the cold gas. Thus, although turbulent dissipation contributes only a small fraction of the energy needed to offset radiative cooling throughout the entire domain, it can provide heating comparable to radiative losses within the cold filaments. Section~\ref{sec:ratio} examines this comparison quantitatively as a function of gas temperature.

\subsection{Dissipative Heating versus Radiative Cooling in \ha-emitting Gas}\label{sec:ratio}

\begin{figure}
\centering
\includegraphics[width=\columnwidth]{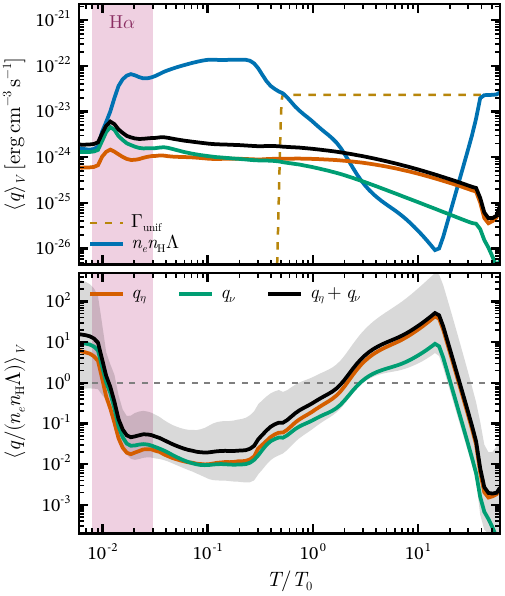}
\caption{Dissipative heating and radiative cooling in the fiducial $1024^3$ simulation at $t\simeq2.37\,\teddy$. The upper panel shows the Ohmic and viscous heating rates, their sum, and the radiative cooling rate, each averaged over gas within individual temperature bins. The prescribed uniform heating rate is shown by the dashed gold curve. The lower panel shows the ratios of Ohmic, viscous, and total dissipative heating to radiative cooling, calculated separately in each computational cell and then averaged within each temperature bin. Gray shading indicates cell-to-cell variations in the total heating-to-cooling ratio, spanning $\langle\mathcal R\rangle_{V,T}10^{\pm2\sigma_{\log_{10}\mathcal R}}$, where $\sigma_{\log_{10}\mathcal R}$ is the standard deviation of the logarithm of the local ratio within each temperature bin. The vertical shaded region marks the adopted \ha-emitting temperature range, $8000~{\rm K}\leq T\leq30000~{\rm K}$.}
\label{fig:heatcool}
\end{figure}

We now examine whether Ohmic and viscous dissipation can supply heating comparable to radiative cooling in gas at temperatures characteristic of \ha-emitting filaments. Figure~\ref{fig:heatcool} compares these heating and cooling rates in the final snapshot of the fiducial $1024^3$ simulation at $t\simeq2.37\,\teddy$. We define the local explicit heating rate as $\mathcal H=\qeta+\qnu$ and the radiative cooling rate as $\mathcal C=\nenH\Lambda(T)$. We use $\langle\cdot\rangle_{V,T}$ to denote a volume-weighted average over gas within a given temperature bin. The upper panel shows the average Ohmic and viscous heating rates and the radiative cooling rate per unit volume as functions of temperature. The lower panel shows the corresponding heating-to-cooling ratios, calculated separately in each computational cell and then averaged within each temperature bin.

Both Ohmic and viscous heating increase overall toward lower gas temperatures. Between the hot and cold peaks of the temperature distribution, the average Ohmic and viscous heating rates per unit volume increase by factors of approximately $30$ and $200$, respectively. The Ohmic heating rate remains relatively constant over a broad range of intermediate temperatures, whereas viscous heating increases more steeply toward lower temperatures. Both reach their maximum values near $1.2\times10^4~{\rm K}$ and decrease at still lower temperatures. Thus, despite their relatively modest variation on the logarithmic axes of Figure~\ref{fig:heatcool}, both heating rates are substantially greater per unit volume in cold gas than in hot gas.

Radiative cooling dominates near $T\simeq10^5~{\rm K}$ ($T/T_0\simeq0.1$), where $\langle\mathcal H\rangle_{V,T}/\langle\mathcal C\rangle_{V,T}\simeq0.015$. As the temperature decreases toward $10^4~{\rm K}$ ($T/T_0\simeq0.01$), the adopted cooling function declines steeply, reducing the radiative cooling rate at fixed density \citep{Schure2009}. The increasing density toward the cold phase partly offsets this decline because the volumetric cooling rate scales as $\mathcal C\propto\rho^2\Lambda(T)$. Nevertheless, the reduction in radiative cooling, combined with enhanced Ohmic and viscous heating near $1.2\times10^4~{\rm K}$, brings the two rates close to balance, with an integrated heating-to-cooling ratio of approximately $0.8$ at the cold temperature peak. At lower temperatures, both heating and cooling decrease, but cooling declines more rapidly, and the ratio reaches approximately $1.2$ in temperature bins between $8000$ and $9000~{\rm K}$. Dissipative heating therefore partially offsets radiative losses near $10^4~{\rm K}$ and can inhibit further cooling to lower temperatures. This may help maintain the prominent cold-gas peak at $1.1\times10^4~{\rm K}$ in the temperature distribution (Figure~\ref{fig:profiles}). Gas at higher temperatures within the \ha\ window can continue cooling toward this cold component, so maintaining gas at H$\alpha$-emitting temperatures does not require heating and cooling to balance at every temperature within the interval.

Throughout the \ha-emitting temperature range, $8000~{\rm K}\leq T\leq30000~{\rm K}$, the prescribed uniform heating is negligible because it is suppressed below $0.5T_0$. Near the cold temperature peak at $T\simeq1.1\times10^4~{\rm K}$, comparing the volume-averaged rates within the same temperature bin gives $\langle-P\nabla\cdot\mathbf{v}\rangle_{V,T}/\langle\mathcal H\rangle_{V,T}\simeq0.1$. Compressive heating and expansion cooling enter the pressure-work average with opposite signs, so this ratio measures their net contribution after cancellation. Explicit dissipation therefore dominates the measured mean heating contributions at these temperatures. This ensures that the cold-gas comparison in Figure~\ref{fig:heatcool} isolates whether dissipative heating alone can offset radiative cooling, without appreciable contributions from the prescribed uniform heating.

Near the cold temperature peak, the volume-weighted mean of the local heating-to-cooling ratio is $\langle\mathcal R\rangle_{V,T}\simeq1.5$, whereas the ratio of the integrated heating and cooling rates within the same temperature bin is approximately $0.8$. The difference arises because the former gives equal weight to each unit volume, while the latter is equivalent to averaging the local ratio weighted by the radiative cooling rate:
\begin{equation}
\frac{\langle\mathcal H\rangle_{V,T}}{\langle\mathcal C\rangle_{V,T}}
=\frac{\langle\mathcal C\mathcal R\rangle_{V,T}}{\langle\mathcal C\rangle_{V,T}}
=\frac{\int_{\mathrm{bin}}\mathcal C\mathcal R\,dV}{\int_{\mathrm{bin}}\mathcal C\,dV}.
\label{eq:cooling_weighted_ratio}
\end{equation}
Because each cell is weighted by $\mathcal C$ in the integrated ratio, strongly cooling regions with $\mathcal R<1$ carry more weight and pull the integrated ratio below unity, whereas weakly cooling regions with $\mathcal R>1$ can elevate the volume-weighted mean $\langle\mathcal R\rangle_{V,T}$ while contributing little to the integrated heating and cooling rates. The mass-weighted mean of $\mathcal R$ also remains close to unity (Appendix~\ref{app:mass}), indicating that dissipative heating remains significant in denser gas. The gray band in the lower panel of Figure~\ref{fig:heatcool} illustrates the substantial variation in local heating-to-cooling ratios among cells at the same temperature. Consistent with this variation, the spatial maps (Figure~\ref{fig:maps}) identify regions within the cold filaments where $\mathcal R\gtrsim1$.

\citet{Fielding2023} identified reconnecting current structures in cold gas formed through radiative cooling, suggesting that magnetic reconnection may contribute to this heating. In our simulations, we calculate the local Ohmic and viscous heating rates but do not determine how much of this dissipation is associated with magnetic reconnection. Observations of cool-core galaxy clusters reveal \ha\ luminosities that can exceed by factors of $10$--$100$ those expected from a single recombination per hydrogen nucleus, assuming gas condenses at the rates inferred from X-ray observations. This suggests that additional ionization or excitation is needed to explain the observed emission. Our simulations do not model these processes, but in Section~\ref{sec:disc_budget}, we examine whether dissipative heating could supply the additional energy required.

\section{Discussion}\label{sec:discussion}

\subsection{From a Dissipation Budget to an \ha\ Luminosity}\label{sec:disc_budget}

To assess the possible contribution of dissipative heating to \ha\ emission, we first consider the luminosity expected from gas cooling into a cold phase. Suppose gas condenses at a rate $\dot M$ and each hydrogen nucleus entering the cold phase undergoes one net recombination. Under case-B conditions at $T\simeq10^4~{\rm K}$, each recombination produces an average of $p_\alpha\simeq0.45$ \ha\ photons. For a hydrogen mass fraction $X_H$, the luminosity is
\begin{equation}
\begin{aligned}
L_\alpha^{(1)}
&=p_\alpha h\nu_\alpha\frac{X_H\dot M}{m_p}\\
&\simeq 3.6\times10^{37}
\left(\frac{X_H}{0.7}\right)
\left(\frac{\dot M}{M_\odot\,{\rm yr}^{-1}}\right)
{\rm erg\,s^{-1}},
\end{aligned}
\label{eq:recombination_baseline}
\end{equation}
where $h\nu_\alpha\simeq1.89~{\rm eV}$ is the energy of an \ha\ photon and $m_p$ is the proton mass. This estimate accounts for one recombination per hydrogen nucleus and does not include additional emission from collisional excitation or repeated ionization and recombination.

Observations of filaments in cool-core galaxy clusters provide an example of why this simple estimate may be insufficient. Comparing observed \ha\ luminosities with gas cooling rates inferred from X-ray observations, \citet{Heckman1989} found emission corresponding to approximately $10$--$100$ recombinations per hydrogen nucleus. Similarly, \citet{McDonald2010} reported \ha\ luminosities about $10$--$100$ times larger than estimates based on one \ha\ photon per recombination. These comparisons suggest that a single passage of gas into the cold phase, accompanied by one recombination per hydrogen nucleus, cannot readily explain the observed emission at the inferred cooling rates. However, the X-ray-derived cooling rates do not directly determine how much gas actually condenses into the cold phase, so the inferred luminosity excess depends on this assumption. Additional excitation or ionization may also contribute to the emission, potentially powered by local dissipation, external radiation, energetic particles, or energy transferred from hotter gas. The observed \ha\ luminosity alone does not establish which of these processes supplies the required energy.

We now consider whether turbulent dissipation can supply enough energy to explain the observed \ha\ luminosity excess. We characterize this excess by $F=L_\alpha/L_\alpha^{(1)}$, where $L_\alpha$ is the observed \ha\ luminosity, and define the additional luminosity that must be explained as $\Delta L_\alpha=L_\alpha-L_\alpha^{(1)}=L_\alpha(1-F^{-1})$. For the observed excess factors $F\sim10$--$100$, this additional emission accounts for most of the observed \ha\ luminosity.

Our simulations allow us to determine how much energy is available from turbulent dissipation. Integrating the Ohmic and viscous heating rates over gas with $8000~{\rm K}\leq T\leq30000~{\rm K}$ gives $Q_{\rm heat}=\int(\qeta+\qnu)\,dV$. We compare this with the total radiative luminosity of the same gas, $L_{\rm rad}=\int\mathcal C\,dV$, which includes emission in all spectral lines and the continuum. The ratio of these powers can be expressed as
\begin{equation}
\begin{aligned}
\mathcal R_{H\alpha}
&\equiv\frac{Q_{\rm heat}}{L_{\rm rad}}\\
&=\frac{\displaystyle\int_{T_1}^{T_2}
\langle q_{\rm heat}\rangle_T
\frac{dV}{d\log T}\,d\log T}
{\displaystyle\int_{T_1}^{T_2}
\langle q_{\rm rad}\rangle_T
\frac{dV}{d\log T}\,d\log T}\\
&=\frac{\displaystyle\int_{T_1}^{T_2}r(T)\,dL_{\rm rad}}
{\displaystyle\int_{T_1}^{T_2}dL_{\rm rad}}
\simeq0.35,
\end{aligned}
\label{eq:halpha_integrated_ratio}
\end{equation}
where $T_1=8000~{\rm K}$, $T_2=30000~{\rm K}$, $r(T)=\langle q_{\rm heat}\rangle_T/\langle q_{\rm rad}\rangle_T$ is the ratio of the volume-averaged heating and cooling rates within each temperature bin, and
\[
dL_{\rm rad}=\langle q_{\rm rad}\rangle_T
\frac{dV}{d\log T}\,d\log T
\]
is the radiative luminosity contributed by gas in that temperature interval. Thus, $\mathcal R_{H\alpha}$ is the radiative-luminosity-weighted average of the temperature-dependent heating-to-cooling ratio. Its value is lower than the ratios of approximately $0.8$ near the cold temperature peak and $1.2$ at $8000$--$9000~{\rm K}$ (Figure~\ref{fig:heatcool}) because the integration includes warmer gas in which radiative cooling substantially exceeds dissipative heating. Overall, turbulent dissipation supplies approximately $35\%$ of the total radiative power emitted by gas within the adopted temperature range.

Whether this energy is sufficient to explain the observed \ha\ excess depends on how efficiently dissipative heating produces \ha\ radiation. Let $f_\alpha=L_\alpha/L_{\rm rad}$ denote the fraction of the total radiative luminosity emitted in \ha, and let $\epsilon_\alpha$ be the fraction of dissipated power that emerges as additional \ha\ emission. If turbulent dissipation accounts for the entire observed excess, then $\epsilon_\alpha Q_{\rm heat}=\Delta L_\alpha$. This requires
\begin{equation}
\frac{Q_{\rm heat}}{L_{\rm rad}}
=\frac{f_\alpha}{\epsilon_\alpha}(1-F^{-1}).
\label{eq:halpha_power_requirement}
\end{equation}
Using our measured ratio $\mathcal R_{H\alpha}\simeq0.35$, the required conversion efficiency is
\begin{equation}
\begin{aligned}
\epsilon_{\alpha,\mathrm{req}}
&\equiv\frac{\Delta L_\alpha}{Q_{\rm heat}}\\
&=\frac{f_\alpha(1-F^{-1})}{\mathcal R_{\ha}}\\
&\simeq2.9f_\alpha(1-F^{-1}).
\end{aligned}
\label{eq:halpha_required_efficiency}
\end{equation}
For $F\gg1$, turbulent dissipation can therefore account for the observed \ha\ excess if approximately $2.9f_\alpha$ of the dissipated power emerges as \ha\ radiation.

To evaluate this requirement, we consider three illustrative values of $f_\alpha$ drawn from the literature: $0.005$ for a simulated multiphase ram-pressure-stripped tail \citep{Chen2026Cocoon}, $0.03$ for photoionized cool clouds \citep{Fabian2002}, and $0.05$ for cold and cool filament gas \citep{Fabian2011}. These correspond to required efficiencies of approximately $1.4\%$, $8.6\%$, and $14.3\%$, respectively, in the limit $F\gg1$. Because these estimates refer to different physical environments and emission models, they should be regarded as illustrative rather than definitive values for the gas in our simulations.

The actual conversion efficiency $\epsilon_\alpha$ need not equal the \ha\ luminosity fraction $f_\alpha$, because these quantities describe different aspects of the emission within the selected temperature range. While $f_\alpha$ measures the fraction of the total radiative luminosity $L_{\rm rad}$ emitted in \ha\ by gas with $8000~{\rm K}\leq T\leq30000~{\rm K}$, $\epsilon_\alpha$ measures the fraction of dissipated energy converted into additional \ha\ radiation. If the dissipated energy were radiated with the same spectral distribution as the total emission from this gas, then $\epsilon_\alpha=f_\alpha$, and turbulent dissipation would account for approximately $35\%$ of the observed \ha\ luminosity. However, within this temperature range, dissipative heating approaches radiative cooling near the cold peak around $10^4~{\rm K}$ while radiative cooling substantially exceeds dissipative heating in the warmer gas (Figure~\ref{fig:heatcool}). Because the dissipated energy is concentrated toward the cooler gas rather than distributed in proportion to radiative cooling across the interval, the ionization and excitation processes responsible for \ha\ emission in that cooler gas may differ from those dominating $L_{\rm rad}$. Consequently, the conversion efficiency of dissipated energy into \ha\ radiation could exceed the luminosity fraction of the selected gas, $\epsilon_\alpha>f_\alpha$.

A useful benchmark for this conversion efficiency is provided by hydrogen recombination. Under case-B conditions, approximately $0.45$ \ha\ photons are emitted per recombination, each carrying $1.89~{\rm eV}$. Compared with the minimum hydrogen ionization energy of $13.6~{\rm eV}$, this corresponds to an idealized conversion efficiency of approximately $6.3\%$ if the deposited energy is used entirely to ionize hydrogen and the resulting ions recombine. This already exceeds the required efficiency of $1.4\%$ for $f_\alpha=0.005$ and is reasonably close to the $8.6\%$ required for $f_\alpha=0.03$. Additional \ha\ emission can arise through collisional excitation by both thermal and nonthermal particles, which can operate simultaneously and alongside recombination \citep{Ferland2009}. For example, direct excitation of hydrogen from the ground state to $n=3$ requires $12.09~{\rm eV}$, implying an idealized maximum conversion efficiency of $1.89/12.09\simeq15.6\%$ if every excitation produces an \ha\ photon. Although the actual efficiency of this excitation channel will be lower because of competing transitions and other energy losses, the combined contributions of recombination and collisional excitation could enhance the overall conversion of dissipated energy into \ha\ radiation beyond the recombination benchmark. The required efficiency of $14.3\%$ for $f_\alpha=0.05$ is more demanding and would require favorable excitation conditions.

The relative importance of these emission processes depends on the temperature, density, ionization state, and particle energy distribution. Observations of the NGC~1275 filament system provide empirical constraints relevant to modeling these emission channels. Recent spatially resolved observations of the [S II] emission-line doublet constrain the electron densities of the optical filaments, revealing differences between their inner and outer regions \citep{Vigneron2026}. Optical emission-line diagnostics of the same filament system also suggest that collisional excitation and mixing may contribute to the excitation of the extended filaments \citep{Rhea2025}. Near $10^4~{\rm K}$, the hydrogen recombination coefficient increases toward lower temperatures, while thermal excitation of transitions with energies substantially above $k_{\rm B}T$ becomes increasingly suppressed \citep{Raga2015,Ferland2009}. Dissipative heating could help maintain hydrogen ionization and sustain recombination emission, while thermal and nonthermal collisional excitation may contribute additional \ha\ photons. Magnetic reconnection may also accelerate nonthermal particles capable of ionizing and exciting hydrogen, potentially modifying the emission-line spectra of cold filaments \citep{Ferland2009,Churazov2013}. These considerations suggest that turbulent dissipation may provide sufficient energy to explain the observed \ha\ excess, although determining the actual conversion efficiency and predicting emission-line ratios will require detailed ionization and excitation modeling beyond the scope of our MHD simulations.

\subsection{Correlation between \ha\ and X-ray Emission}
\label{sec:disc_xray}

An approximately linear correlation between \ha\ and X-ray surface brightness has been observed in ram-pressure-stripped galaxy tails \citep{Sun2022} and in cool-core cluster filaments, after separating the X-ray emission associated with the filaments from that of the diffuse halo \citep{Olivares2025}. Turbulent mixing between hot and cold gas offers a possible explanation for this relationship. At the interfaces between these phases, hot gas can mix with cooler material, transferring thermal energy that is subsequently radiated \citep{Fielding2020}. The \ha\ and X-ray emission can thus originate from different temperature components of the same multiphase structures. In hydrodynamic wind-tunnel simulations, \citet{Chen2026Cocoon} find \ha-emitting clumps embedded in an X-ray-emitting cocoon. Turbulent mixing transfers gas to lower temperatures before much of its thermal energy is radiated in X-rays. After smoothing on scales comparable to the tail width, their fiducial model reproduces the observed X-ray-to-\ha\ surface-brightness ratio. This suggests that variations in the amount of multiphase gas along the line of sight, provided its thermal structure remains similar, can produce correlated changes in the surface brightness of both components.

Our simulations identify dissipative heating as an additional process relevant to this relationship. The adopted emissivity prescription produces a spatial association between \ha\ emission from the cooler sides of filaments and soft-X-ray emission from adjacent hotter gas (Appendix~\ref{app:emissivity}). We find that Ohmic and viscous dissipation preferentially heat the cold gas, providing thermal input comparable to its radiative losses near $10^4~{\rm K}$, while the prescribed heating maintains the surrounding hot gas. Localized turbulent dissipation can therefore contribute substantially to the energy radiated by the cold component of multiphase structures that also emit X-rays. Magnetic fields can further influence the geometry of the interfaces and the distribution of gas temperatures \citep{Mohapatra2026}. Together, these processes provide a physical basis for investigating the observed correlation between \ha\ and X-ray emission. Quantitative predictions for its slope, normalization, and scatter would require measuring projected surface brightnesses in matched filament apertures, extending the present analysis of dissipative heating.

\subsection{Magnetic Reconnection and Dissipative Heating}\label{sec:disc_recon}

Magnetic reconnection has been proposed as a source of heating for cold filaments \citep{Churazov2013}, and \citet{Fielding2023} identified reconnecting current structures associated with cold gas formed through thermal instability. In our simulations, both Ohmic and viscous dissipation contribute substantially to the heating of cold gas. Reconnection could contribute to this heating directly through Ohmic dissipation and indirectly through the conversion of magnetic energy into plasma motions that subsequently dissipate through viscosity.

When magnetic field lines reconnect, magnetic tension can drive the retraction of newly connected field lines and accelerate the surrounding gas \citep{Longcope2009}. The transfer of magnetic energy into kinetic energy is described by the magnetic-energy equation,
\begin{equation}
\partial_t\left(\frac{B^2}{2}\right)
+\nabla\cdot\mathbf F_B
=-\mathcal W_L-\qeta,
\label{eq:magnetic_energy_transfer}
\end{equation}
where
\begin{equation}
\mathbf F_B=B^2\mathbf v-(\mathbf v\cdot\mathbf B)\mathbf B
+\eta\,\mathbf J\times\mathbf B
\end{equation}
is the Poynting flux, and $\mathcal W_L\equiv\mathbf v\cdot(\mathbf J\times\mathbf B)$ is the work done by the Lorentz force on the gas. Positive $\mathcal W_L$ represents a transfer of magnetic energy into kinetic energy. Because $\mathcal W_L$ is a signed quantity, averaging it over gas within a given temperature range can obscure localized magnetic-to-kinetic energy transfer. For example, positive work in reconnection-driven outflows may be partially offset by negative work in neighboring inflows or turbulent motions. A small or negative average therefore does not exclude substantial localized acceleration by magnetic forces. Identifying the contribution from magnetic tension associated with reconnection requires examining the spatial distribution of the Lorentz work together with the magnetic-field and velocity structure.

The resulting plasma motions can generate velocity gradients that dissipate kinetic energy through viscosity, a process demonstrated in coronal MHD simulations \citep{Reid2023}. Thus, magnetic reconnection can contribute to viscous as well as Ohmic heating. Although viscous dissipation exceeds Ohmic dissipation in our simulations, we have not determined how much of the viscous heating results from magnetic relaxation rather than turbulent driving or motions associated with radiative cooling.

The total dissipative heating budget measured in our simulations shows that only a relatively small energy input is needed compared with the total radiative losses of the multiphase system. In the fiducial simulation, the injected turbulent power is less than $3\%$ of the radiative cooling rate integrated over the entire computational domain. Nevertheless, approximately two thirds of the explicitly dissipated power is deposited in gas within the \ha-emitting temperature range, and dissipative heating becomes comparable to radiative cooling near the cold temperature peak around $10^4~{\rm K}$. Thus, a mechanism such as magnetic reconnection need not dominate the global energy budget to contribute substantially to filament heating. Instead, a sufficient fraction of the released energy must be deposited in the cold gas rather than distributed throughout the volume-filling hot phase.

The relative importance of Ohmic and viscous heating may also depend on the transport properties of the gas. Under representative filament conditions, classical Coulomb transport in fully ionized plasma gives $\nu_\parallel/\eta_\parallel\gg1$ \citep{Braginskii1965,Schekochihin2005}. These parallel transport coefficients do not directly determine the effective isotropic resistivity and viscosity in magnetized, potentially partially ionized gas. Moreover, a small resistivity does not necessarily imply weak local Ohmic heating. Across a magnetic-field reversal of amplitude $\Delta B$ and thickness $\delta_B$, the Ohmic heating rate per unit volume scales as $\qeta\sim\eta(\Delta B/\delta_B)^2$. Sufficiently sharp magnetic gradients can therefore produce substantial local Ohmic heating even when the resistivity is small.

Future work should examine the heating produced by thinner current sheets at larger Lundquist numbers. Taking $\ell_{\rm cs}=0.1L$ as an illustrative current-sheet length and using the rms Alfv\'en speed of the cold gas in the fiducial simulation, the condition $S_{\rm cs}\equiv\ell_{\rm cs}v_A/\eta\gtrsim10^4$ requires $\eta\lesssim5.4\times10^{-5}L_0v_0$. Extrapolating the coefficient scaling used for simulations in which the total explicit dissipation is comparable to the injected turbulent power, $\eta\simeq5\eta_{\rm ref}\propto N^{-4/3}$, suggests a resolution of approximately $N\simeq8\times10^3$ cells along each dimension. GPU-accelerated codes such as AthenaK \citep{Stone2026} offer a possible route toward simulations at these demanding resolutions. This estimate identifies a potential numerical regime for investigating plasmoid-mediated reconnection, rather than establishing that such a regime has been reached in the present simulations \citep{HuangBhattacharjee2010}.

\subsection{Other Heating Mechanisms in Multiphase Gas}\label{sec:disc_other}

Several processes can supply energy to cold gas embedded in hotter environments, including the interstellar, circumgalactic, and intracluster media. Thermal conduction and turbulent mixing can transfer energy from surrounding hot gas into cooler structures, with the efficiency of this transfer depending on transport through magnetized interfaces \citep{Sparks2012,Fabian2011}. Cosmic-ray streaming provides another possible source of heating, although its effectiveness depends on cosmic-ray pressure gradients, transport and coupling to the gas, and the geometry of the cold structures \citep{Ruszkowski2018}. In cluster filaments, maintaining such heating may require a continuing supply of cosmic rays involving transport from the surrounding ICM. The availability and effectiveness of this replenishment remain uncertain.

Recent ideal-MHD simulations of turbulent radiative mixing layers by \citet{Mohapatra2026} show that magnetic fields can substantially suppress turbulent mixing and radiative cooling. Magnetic tension weakens the turbulent motions that entrain hot gas and reduces the small-scale folding of the interface, thereby decreasing the supply of hot-gas enthalpy to the cooling layer. In configurations with oppositely directed magnetic fields, current sheets form at the interface and the morphology of the cooling gas changes, but the stronger mixing found in hydrodynamic simulations is not restored. Furthermore, the integrated radiative cooling rates remain consistent with the enthalpy supplied by hot gas, including in the polarity-reversing configurations. The authors therefore find no evidence for an additional dominant contribution from magnetic reconnection to the overall energy budget of their mixing layers. However, their MHD cooling rates have not converged with numerical resolution. Whereas the hydrodynamic cooling rates remain approximately independent of resolution, the MHD cooling rates continue to decrease as resolution increases. This behavior suggests that the suppression of radiative cooling by magnetic fields may be stronger than measured at their highest resolution.

Our simulations address a complementary question: how turbulent energy is dissipated in a magnetized multiphase medium and how the resulting heating is distributed among the thermal phases. Unlike the ideal-MHD mixing-layer calculations of \citet{Mohapatra2026}, our simulations explicitly include resistivity and viscosity, allowing us to quantify the corresponding heating rates directly. In the regime where explicit dissipation accounts for most of the injected turbulent power, the volume-integrated dissipation power becomes relatively insensitive to the transport coefficients, and the preferential deposition of approximately two thirds of the Ohmic and viscous heating in \ha-emitting gas is numerically robust across the resolutions investigated. This heating can become comparable to radiative cooling near $10^4~{\rm K}$. Thus, the finding that radiative losses in turbulent mixing layers are supplied primarily by hot-gas enthalpy does not preclude a substantial contribution from localized dissipation within cold structures. Magnetic reconnection remains a possible contributor to the measured Ohmic and viscous heating, and these dissipative processes may operate alongside conduction, turbulent mixing, and other forms of energy transport in sustaining cold, radiatively emitting gas.

\section{Summary and Conclusions}\label{sec:conclusions}

We have investigated dissipative heating in three-dimensional simulations of driven MHD turbulence in radiatively cooling, thermally unstable gas. By including explicit resistivity and viscosity, we directly quantify the conversion of magnetic and kinetic energy into heat and determine how this heating is distributed among the thermal phases. Our principal findings are as follows.

\begin{itemize}

\item \textbf{Dissipative heating exhibits numerical convergence.} In the regime where explicit dissipation accounts for most of the injected turbulent power, the total heating rate becomes relatively insensitive to resistivity and viscosity. The fraction of dissipative heating deposited in gas at filament temperatures remains nearly unchanged as the numerical resolution increases and the transport coefficients decrease. This numerical robustness suggests that the distribution of dissipative heating among the thermal phases is primarily controlled by the resolved turbulent dynamics and multiphase structure, rather than the detailed properties of individual dissipation regions.

\item \textbf{Dissipative heating is preferentially deposited in cold, filamentary gas.} Approximately two thirds of the total explicitly dissipated power is deposited in gas with temperatures between $8000$ and $30000~{\rm K}$, even though this gas occupies only about $9\%$ of the computational volume in the final fiducial snapshot. Turbulent dissipation therefore provides a substantial source of heating concentrated in the cold gas, rather than distributing the available energy uniformly throughout the multiphase medium.

\item \textbf{Dissipative heating becomes comparable to radiative cooling near $10^4~{\rm K}$.} The combined Ohmic and viscous heating rate approaches the radiative cooling rate at temperatures characteristic of \ha-emitting filaments and can exceed it at somewhat lower temperatures. Dissipative heating can therefore counteract radiative losses and help maintain gas near $10^4~{\rm K}$. Importantly, the injected turbulent power amounts to less than $3\%$ of the total radiative cooling rate integrated over the computational domain. The effectiveness of dissipative heating in cold filaments arises not from its dominance of the global energy budget, but from the preferential deposition of a substantial fraction of the available mechanical energy in the cold gas.

\end{itemize}

These results establish the energetic plausibility of turbulent dissipation as an important mechanism for sustaining cold, radiatively emitting structures embedded in hotter gas. The physical processes investigated here are relevant to multiphase environments throughout the interstellar, circumgalactic, and intracluster media. The numerical robustness of the heating rates and their distribution among thermal phases demonstrates that the energetic importance of dissipation can be established without resolving the detailed reconnection physics of individual current sheets.

Magnetic reconnection is a possible contributor to this heating, both through direct Ohmic dissipation and through the subsequent viscous dissipation of reconnection-driven flows. Reconnection may also accelerate nonthermal particles that contribute to ionization and excitation in the cold gas, potentially influencing its emission-line spectra. These possibilities connect the dissipative heating demonstrated here to the observed emission from multiphase filaments. Future studies incorporating particle acceleration and detailed ionization and excitation processes can build on these results to predict \ha\ luminosities and diagnostic emission-line ratios.

\begin{acknowledgments}
The authors acknowledge the Texas Advanced Computing Center (TACC) at The University of Texas at Austin for providing computational resources that have contributed to the research results reported in this paper. This work used the Stampede3 system at TACC [award \#2320757] through allocations TG-PHY240116, TG-PHY250146, and TG-PHY260428 from the Advanced Cyberinfrastructure Coordination Ecosystem: Services \& Support (ACCESS) program, which is supported by National Science Foundation grants \#2138259, \#2138286, \#2138307, \#2137603, and \#2138296.

We used the large language models Claude (Anthropic; Opus 5 and Fable 5) and ChatGPT (OpenAI; GPT-6 Sol and Astra) to assist with manuscript revision and the development of simulation analysis scripts. All AI-assisted text and code were reviewed and verified by the authors, who take full responsibility for the manuscript.
\end{acknowledgments}

\section*{Data Availability}
The simulation data are available from the corresponding author upon reasonable request. The analysis scripts and
three-dimensional visualizations will be available at \url{https://github.com/Mingxuan-Liu/Filament-Heating}.

\software{
Athena++ \citep{Stone2020},
Julia \citep{Bezanson2017},
CairoMakie \citep{DanischKrumbiegel2021},
\href{https://github.com/JuliaIO/HDF5.jl}{HDF5.jl},
FFTW.jl \citep{FrigoJohnson2005},
DataFrames.jl \citep{BouchetValatKaminski2023},
DataInterpolations.jl \citep{Bhagavan2024},
\href{https://github.com/JuliaFolds2/OhMyThreads.jl}{OhMyThreads.jl},
NumPy \citep{Harris2020},
SciPy \citep{Virtanen2020},
Matplotlib \citep{Hunter2007},
\href{https://www.h5py.org/}{h5py},
PyAtomDB \citep{FosterHeuer2020}
}

\appendix

\section{Magnetic Energy Spectra}\label{app:spectra}

\begin{figure}[t]
\centering
\includegraphics[width=\columnwidth]{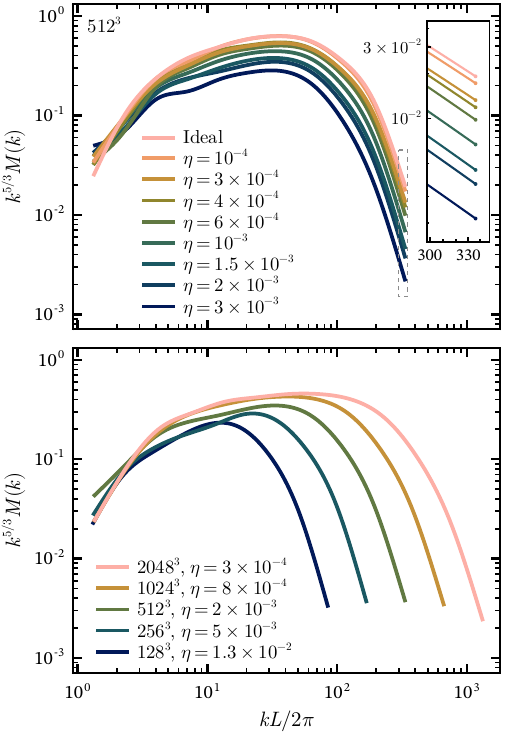}
\caption{Magnetic energy spectra at different numerical resolutions and transport coefficients. Here $M(k)$ is the magnetic energy density per unit wavenumber, obtained by dividing the magnetic energy density in each logarithmically spaced wavenumber shell by its width. We plot the compensated spectra, $k^{5/3}M(k)$, against $kL/(2\pi)$, so that a spectrum proportional to $k^{-5/3}$ would appear flat. The upper panel shows the $512^3$ parameter survey at $t=4.74\,\teddy$, including the ideal-MHD simulation with $\eta=\nu=0$. The inset magnifies the high-wavenumber tail. The lower panel compares results at different numerical resolutions, from $128^3$ to $2048^3$, with transport coefficients $\eta=\nu\simeq5\eta_{\rm ref}(N)$ used for the filament-heating analysis. The $128^3$, $256^3$, and $512^3$ spectra are shown at $t=4.74\,\teddy$, the fiducial $1024^3$ spectrum at $t=2.37\,\teddy$, and the refined $2048^3$ spectrum at $t=2.49\,\teddy$. In both panels, $\eta=\nu$, and the transport coefficient values in the legends are given in units of $L_0v_0$.}
\label{fig:spectra}
\end{figure}

The upper panel of Figure~\ref{fig:spectra} compares the magnetic energy spectra of the $512^3$ parameter survey, including the ideal-MHD simulation with $\eta=\nu=0$. Increasing $\eta=\nu$ reduces magnetic power over intermediate and high wavenumbers. The inset highlights the differences between the spectra at high wavenumbers, showing that even the smallest nonzero transport coefficients, $\eta=\nu=10^{-4}L_0v_0$, produce a noticeable departure from the ideal-MHD result. This demonstrates that explicit resistivity and viscosity affect the resolved magnetic field even at the smallest nonzero values considered.

For uniform resistivity, the resistive damping rate of a magnetic Fourier amplitude is $\eta k^2$, so direct resistive damping becomes stronger at higher wavenumbers. However, increasing resistivity and viscosity can also modify the magnetic energy spectrum at intermediate wavenumbers, rather than merely suppressing magnetic power at the smallest resolved scales. Because $\nu$ increases together with $\eta$ in our simulations, viscous damping modifies the velocity field and the gradients responsible for stretching and compressing magnetic field lines, thereby affecting magnetic amplification and the distribution of magnetic energy across scales. Previous MHD simulations have shown that the separation between forcing and dissipation scales can influence both the energy spectra and the transfer of energy between kinetic and magnetic components \citep{Grete2023}. These effects may explain why increasing the transport coefficients suppresses magnetic power over a substantial range of wavenumbers, rather than only near the high-wavenumber cutoff. Indeed, the corresponding kinetic energy spectra (not shown) exhibit progressively stronger suppression at intermediate and high wavenumbers as the transport coefficients increase, whereas runs with smaller coefficients retain more kinetic power at these scales to drive turbulent stretching and folding of the magnetic field. While this indicates that viscous damping of intermediate-scale motions contributes to the reduced magnetic power, quantitatively separating the direct effects of resistivity from the indirect effects of viscosity on the magnetic energy distribution would require varying $\eta$ and $\nu$ independently.

The lower panel compares magnetic energy spectra from simulations with resolutions ranging from $128^3$ to $2048^3$, using transport coefficients $\eta=\nu\simeq5\eta_{\rm ref}(N)$. As resolution increases and the coefficients decrease, the suppression of magnetic power shifts to higher wavenumbers, extending the range of resolved magnetic fluctuations. The higher-resolution spectra have broadly similar amplitudes over part of their overlapping wavenumber range, although their detailed shapes and high-wavenumber cutoffs differ. The $2048^3$ run inherited the statistically steady multiphase flow of its $1024^3$ parent, with $\eta$ and $\nu$ reduced according to the same approximate $N^{-4/3}$ scaling. At a wavelength of eight refined cells ($kL/(2\pi)=256$), the resistive damping time of a magnetic Fourier amplitude is $(\eta k^2)^{-1}\simeq0.039\,\teddy$. The $0.12\,\teddy$ between refinement and the plotted snapshot thus spans about three damping times at this scale, giving the high-wavenumber field enough time to respond to the reduced resistivity. Over the final $0.08\,\teddy$, the volume-integrated explicit heating fluctuated by only $0.9\%$ rms about its mean, with $f_{\rm exp}=1.00$ compared with $1.15$ in the parent run.

The compensated magnetic energy spectra do not exhibit an extended $k^{-5/3}$ range. However, the defining characteristic of an inertial range is an approximately constant flux of energy across scales, rather than a particular spectral slope. The absence of a magnetic $k^{-5/3}$ spectrum therefore does not necessarily imply the absence of an inertial range, since MHD turbulence can exhibit different spectral scalings \citep{Grete2023}. The $\eta=\nu\propto N^{-4/3}$ scaling adopted in Section~\ref{sec:numerical} is motivated by a Kolmogorov estimate for velocity fluctuations and tested using the measured dissipative heating rates, rather than inferred from the magnetic energy spectra.

\section{Global Energy Balance}\label{app:budget}

\begin{figure}
\centering
\includegraphics[width=\columnwidth]{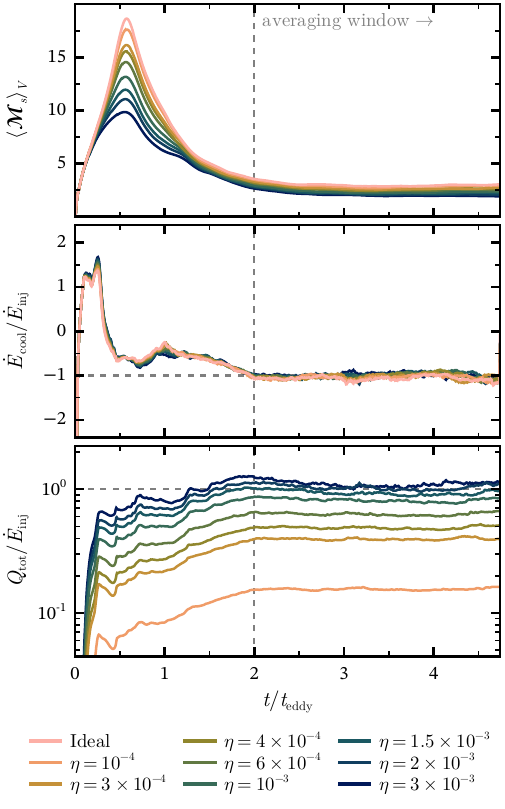}
\caption{Time evolution of the $512^3$ simulations with different resistivities and viscosities. The upper panel shows the volume-averaged sonic Mach number. The middle panel shows the net rate of energy gain or loss from prescribed heating and radiative cooling, $\dot E_{\rm cool}$, normalized by the injected turbulent power, \Einj. The lower panel shows the total explicitly dissipated Ohmic and viscous power, $\Qtot/\Einj$. The transport coefficients satisfy $\nu=\eta$ and are expressed in units of $L_0v_0$. The vertical dashed line marks the beginning of the averaging interval at $t=2\,\teddy$. The ideal-MHD reference simulation has $\eta=\nu=0$ and therefore no explicit Ohmic or viscous heating; it is omitted from the lower panel.}
\label{fig:history}
\end{figure}

Figure~\ref{fig:history} shows the time evolution of the $512^3$ simulations with different resistivities and viscosities. The panels display the volume-averaged sonic Mach number, the net contribution of radiative cooling and prescribed heating to the energy budget, and the total explicitly dissipated power. Following the initial transient, the Mach numbers and dissipative heating rates settle into approximately statistically steady fluctuations for $t\gtrsim2\,\teddy$. We therefore calculate time averages over $2\leq t/\teddy\lesssim4.7$, with the temporal variations over this interval represented by the scatter reported in Figures~\ref{fig:numdiss} and \ref{fig:convergence}. The fiducial $1024^3$ simulation and the restarted calculations use the separate averaging intervals specified in Table~\ref{tab:suite}.

The middle panel of Figure~\ref{fig:history} shows the net energy gain or loss resulting from radiative cooling and prescribed heating. Integrating the total-energy equation, Equation~(\ref{eq:energy}), over the periodic computational domain gives
\begin{align}
\frac{dE_{\rm box}}{dt} &= \Einj+\dot E_{\rm cool}, \nonumber\\
\dot E_{\rm cool} &= \int_V\left[\Gamma(T)-\nenH\Lambda(T)\right]dV,
\label{eq:box_energy_balance}
\end{align}
where $E_{\rm box}$ includes thermal, kinetic, and magnetic energy. Because the periodic boundaries permit no net energy flux through the domain boundaries, the total energy remains constant when $\dot E_{\rm cool}/\Einj=-1$. The net radiative losses, after accounting for prescribed heating, exactly offset the injected turbulent power. The time-averaged values remain close to $-1$ for all the simulations shown, indicating approximate global energy balance. Ohmic and viscous dissipation do not appear as additional terms on the right-hand side because they convert magnetic and kinetic energy into thermal energy without changing the total energy of the domain.

The bottom panel shows the volume-integrated Ohmic and viscous heating rates, normalized by the injected turbulent power. Unlike the net contribution of cooling and prescribed heating, these rates measure how much magnetic and kinetic energy is converted into heat through explicit dissipation. The simulations exhibit similar global energy balances even though the explicitly dissipated power varies substantially with resistivity and viscosity. At sufficiently large transport coefficients, the total explicit dissipative heating approaches the injected turbulent power, consistent with Ohmic and viscous dissipation accounting for most of the mechanical energy converted into heat. Thus, the global energy balance and the explicitly measured dissipative heating provide complementary information about the evolution of the simulated multiphase gas.

\section{Mass-weighted Statistics}\label{app:mass}

\begin{figure}
\centering
\includegraphics[width=\columnwidth]{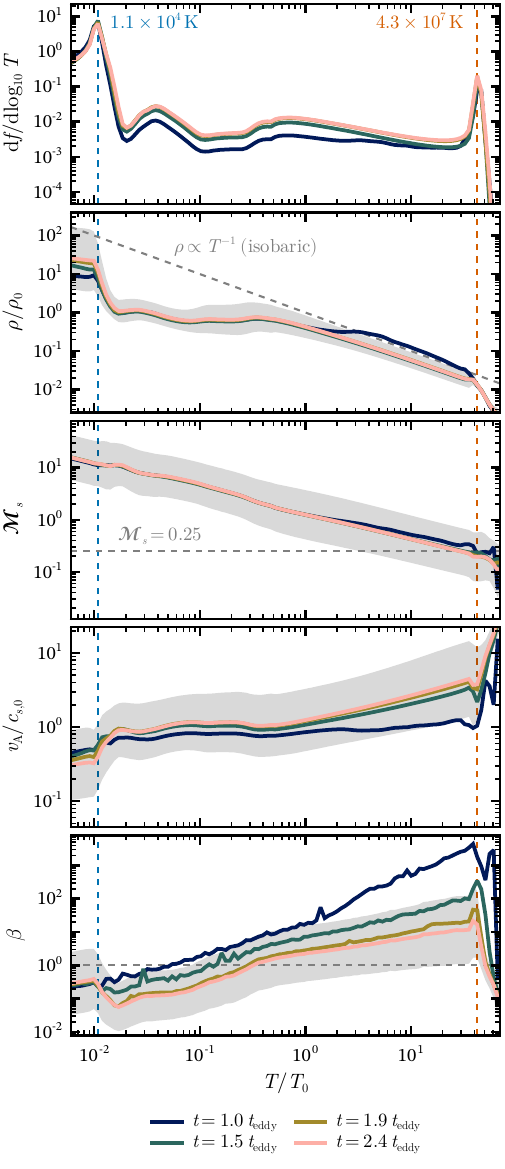}
\caption{Mass-weighted temperature distribution and gas properties for the same simulation times as Figure~\ref{fig:profiles}. The temperature distribution is normalized so that its integral over logarithmic temperature between $10^3$ and $10^8~{\rm K}$ equals unity. The lower panels show the mass-weighted mean density, sonic Mach number in the lab frame, rms Alfv\'en speed, and plasma beta within each temperature bin. Gray bands indicate cell-to-cell scatter in the final snapshot, extending from $q_c10^{-2\sigma}$ to $q_c10^{2\sigma}$, where $q_c$ is the plotted value and $\sigma$ is the mass-weighted standard deviation of $\log_{10}q$ within each temperature bin. Blue and red vertical lines mark the cold and hot temperature peaks identified in the volume-weighted distribution.}
\label{fig:profiles_mass}
\end{figure}

\begin{figure}
\centering
\includegraphics[width=\columnwidth]{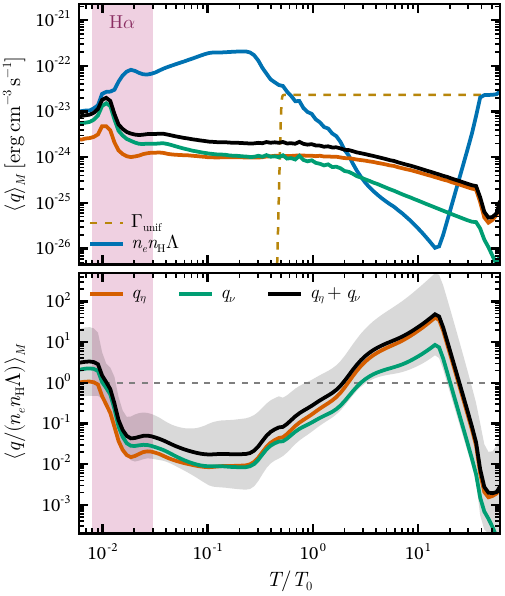}
\caption{Mass-weighted heating and cooling rates for the same fiducial snapshot as Figure~\ref{fig:heatcool}. The upper panel shows the Ohmic and viscous heating rates, their sum, and the radiative cooling rate, each averaged over gas within individual temperature bins, with each computational cell weighted by its mass. The lower panel shows the corresponding heating-to-cooling ratios, calculated separately in each cell and then averaged using the same mass weighting. Gray shading indicates variations in the total heating-to-cooling ratio among cells within each temperature bin, spanning $\langle\mathcal R\rangle_{M,T}10^{\pm2\sigma_{\log_{10}\mathcal R}}$, where $\sigma_{\log_{10}\mathcal R}$ is the mass-weighted standard deviation of the logarithm of the local ratio.}
\label{fig:heatcool_mass}
\end{figure}

Figures~\ref{fig:profiles_mass} and \ref{fig:heatcool_mass} show the same temperature-dependent quantities as Figures~\ref{fig:profiles} and \ref{fig:heatcool}, but with averages weighted by gas mass rather than volume. For a quantity $q$, the mass-weighted mean within a temperature bin is defined as
\begin{equation}
\langle q\rangle_{M,T}
=\frac{\int_{\mathrm{bin}}\rho q\,dV}{\int_{\mathrm{bin}}\rho\,dV}
=\frac{\langle\rho q\rangle_{V,T}}{\langle\rho\rangle_{V,T}}.
\label{eq:mass_weighted_mean}
\end{equation}
Each computational cell therefore contributes in proportion to its mass, giving denser gas greater weight in the average. Similarly, the mass-weighted temperature distribution shows the fraction of the total gas mass at each temperature, rather than the fraction of the computational volume. Consequently, cold gas contributes a much larger fraction to the mass-weighted distribution than to the volume-weighted distribution in Figure~\ref{fig:profiles}.

Mass weighting affects the average gas properties differently, depending on their relationship with density. Near $T\simeq1.1\times10^4~{\rm K}$, the mean density increases from approximately $7\rho_0$ under volume weighting to $13\rho_0$ under mass weighting. The rms Alfv\'en speed decreases from approximately $0.5c_{s,0}$ to $0.4c_{s,0}$, while the mean plasma beta increases from approximately $0.2$ to $0.3$, remaining below unity. The mean sonic Mach number remains approximately $12$. Thus, although mass weighting changes the average values of several quantities, gas near $10^4~{\rm K}$ remains supersonic and magnetically dominated on average under either weighting.

The temperature distributions and the averages within individual temperature bins provide different information. Integrating the mass-weighted temperature distribution over a temperature interval gives the fraction of the total mass in that interval. In contrast, the average of a gas property within a temperature bin does not depend directly on how much gas occupies that bin. Therefore, a prominent peak in the mass-weighted temperature distribution does not necessarily correspond to a maximum in the average density, magnetic field strength, or heating rate. If the density were uniform within each temperature bin, the mass-weighted and volume-weighted averages of these quantities would coincide.

The heating-to-cooling ratios in Figure~\ref{fig:heatcool_mass} are generally lower under mass weighting near $T\simeq1.1\times10^4~{\rm K}$. The mean local ratio of total dissipative heating to radiative cooling decreases from approximately $1.5$ under volume weighting to approximately unity under mass weighting. This indicates that denser gas tends to have smaller heating-to-cooling ratios within this temperature range. At fixed temperature and composition, the radiative cooling rate per unit volume scales as $\rho^2$, so denser gas generally experiences stronger radiative cooling. The mass-weighted mean Ohmic and viscous heating rates are both approximately four times their volume-weighted values, while the mean radiative cooling rate increases somewhat more. Thus, the lower heating-to-cooling ratio under mass weighting reflects the greater relative importance of radiative cooling in denser gas, even though dissipative heating per unit volume is also enhanced. These averages retain the units of heating or cooling per unit volume per unit time. They should not be confused with the volume-integrated powers discussed in Section~\ref{sec:where}, which are independent of the statistical weighting used here.

\section{\ha\ and Soft X-ray Emissivity}\label{app:emissivity}

In each cell, we multiply $\nenH$ by a temperature-dependent coefficient to obtain the power emitted per unit volume in each band. For \ha\ we include case B recombination and electron-impact excitation of neutral hydrogen. For soft X-rays we use PyAtomDB \citep{FosterHeuer2020}, assuming solar abundances and collisional ionization equilibrium. Below $10^4~{\rm K}$, we hold both coefficients at their $10^4~{\rm K}$ values.

\begin{figure}[ht]
\centering
\includegraphics[width=\columnwidth]{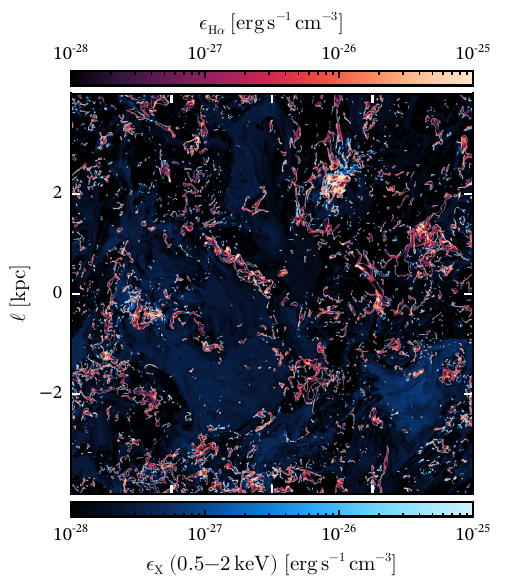}
\caption{Intrinsic \ha\ and $0.5$--$2$~keV X-ray emissivities in the same central slice of the $2048^3$ run as shown in Figure~\ref{fig:maps} at $t\simeq2.5\,\teddy$. The slice is one cell (3.9 pc) thick, and both colorbars use the same logarithmic scale in $\mathrm{erg\,s^{-1}\,cm^{-3}}$.}
\label{fig:emissivity_midplane}
\end{figure}

\clearpage

\newpage
\bibliography{reference}
\bibliographystyle{aasjournalv7}
\end{document}